\documentclass[11pt]{article}

\usepackage[margin=1in]{geometry}
\usepackage{times}
\usepackage{amsmath,amssymb,amsthm}
\usepackage[round]{natbib}
\usepackage{graphicx}
\usepackage{url}
\usepackage{booktabs}
\usepackage{multirow}
\usepackage{makecell}
\usepackage{adjustbox}
\usepackage[table]{xcolor}
\usepackage[colorlinks=true,linkcolor=blue,citecolor=blue,urlcolor=blue]{hyperref}

\definecolor{oursbg}{RGB}{230,238,250}
\definecolor{worst}{RGB}{200,30,30}

\theoremstyle{plain}
\newtheorem{theorem}{Theorem}
\newtheorem{lemma}[theorem]{Lemma}
\newtheorem{corollary}[theorem]{Corollary}
\newtheorem{proposition}[theorem]{Proposition}

\newenvironment{keywords}{\par\medskip\noindent\textbf{Keywords:}\ }{\par}

\title{Learning under Target-Dependent Erasure:\\ Risk Laws and Shift Propagation in Millimeter-Wave Pose Sensing}
\author{%
  Shuntian Zheng\\ University of Warwick\\ \texttt{shuntian.zheng@warwick.ac.uk} 
}
\date{}

\providecommand{\E}{\mathbb{E}}
\providecommand{\R}{\mathbb{R}}
\providecommand{\PP}{\mathbb{P}}
\newcommand{\Var}{\operatorname{Var}}
\newcommand{\Lip}{\operatorname{Lip}}
\newcommand{\TV}{\operatorname{TV}}
\newcommand{\KL}{\operatorname{KL}}
\newcommand{\tr}{\operatorname{tr}}
\newcommand{\Vis}{V}            % visible parts
\newcommand{\Era}{E}            % erased parts
\newcommand{\Kg}{K_{\Era|\Vis}} % conditional gain
\newcommand{\Wv}{W_{\Vis}}      % shrinkage matrix
\newcommand{\Gv}{\Gamma_{\Vis}} % marginal covariance of visible observation
\newcommand{\Nv}{\Psi_{\Vis}}   % measurement-noise covariance of visible parts
\newcommand{\src}{\pi}
\newenvironment{informal}[1]{\par\medskip\noindent\textbf{#1.}\ \itshape}{\par\medskip}
\newenvironment{proofof}[1]{\par\noindent{\bfseries\upshape #1.\ }}{\qed\par\medskip}
\newcommand{\tgt}{\pi'}

\begin{document}

\maketitle

\begin{abstract}%
Millimeter-wave radar senses human pose through information that is heterogeneous across body parts, intermittent across frames, and erased by the pose itself through occlusion. An estimator trained on such data borrows the parts that it cannot measure from the training prior, and when the population changes while the sensor does not, the change reaches these parts through two channels: the shrinkage bias of the visible parts, propagated through the conditional prior, and a change of the conditional prior itself. For Gaussian priors, the propagated bias is unavoidable in the minimax sense without target data, and its minimax regret is the product of a propagation factor of order $(\sigma^2)^{\beta_J}$, where $\beta_J<2$ is the lower-tail exponent of the information and $\sigma^2$ the noise level, and an estimation factor of order $1/N$ in the number of unlabelled target observations; halving it costs either twice the target data or $3.01/\beta_J$\,dB of signal-to-noise ratio. Under self-masking erasure, a further component, the price of self-masking, depends on neither. The same information profile sets the Bayes risk, which decays as $\sigma^{2\min(\beta,mT,1)}$ in terms of the lower tails of the pose-dependent gain and of the scintillation over $T$ looks. Exact Bayes computations on real poses reproduce these rates, and on two public mmWave datasets trained networks apply the source conditional prior to their own visible estimates, with an excess risk that grows with the noise level at a rate comparable to that of the risk.%
\end{abstract}


% ==================================================================
\section{Introduction}\label{sec:intro}
% ==================================================================

Millimeter-wave (mmWave) radar can estimate human pose without cameras, which makes it attractive where lighting is poor or privacy is a concern \cite{zheng2025person,zheng2026doppler}. The information that such a sensor provides about a body part differs from that of an image in three ways: it depends strongly on the orientation of the part relative to the sensor, it fluctuates from frame to frame, and it vanishes when the body occludes the part, so that whether a part is observed depends on where it is. The information is therefore \textbf{heterogeneous}, \textbf{intermittent}, and \textbf{target-dependent}. An estimator trained on such data learns two things at once: how to read the parts that are observed, and how to fill in the parts that are not from the statistics of the poses seen during training.

This second role of the training distribution becomes visible when a system calibrated on one group of users, actions, or body orientations is deployed on another, while the sensor, and hence the way in which poses are measured and erased, stays the same. Sensing accuracy is usually analyzed through Cram\'er--Rao bounds and their Bayesian counterparts \citep{gill1995vantrees}, which describe a single population with information bounded away from zero, and practical progress in mmWave pose estimation has largely been sought through higher resolution, more antennas, and larger models \cite{zheng2026learn,zheng2026physics}. Neither view answers the question that this paper addresses: \emph{when information is heterogeneous, intermittent, and determined by the target, which part of the regret caused by a change of population can be removed by more precise measurements, which by unlabelled data from the new population, which by neither, and at what rates?}

Existing theory covers parts of this question: learning with missing covariates \citep{lemorvan2020linear,ayme2022nearoptimal}, label shift, in which unlabelled target data reveal a change of the target distribution \citep{lipton2018detecting}, and changes of the missingness mechanism under a fixed data distribution \citep{zhou2023domain,rockenschaub2024impact}. None of them covers the combination that arises here: a high-dimensional target, erasure of a coordinate that depends on its own value (\emph{self-masking}), and a change of population that shifts the prior while the erasure mechanism stays the same. Our setting is thus the analogue of label shift for a continuous, partially observed target, complementary to missingness shift, in which the mechanism changes and the data distribution is fixed.

Our starting point is a structural observation: \emph{the less a part is measured, the more its estimate is borrowed from the prior.} A weakly measured part is shrunk towards the prior, and an erased part is filled in from the conditional prior given the visible parts. A prior shift therefore reaches the borrowed part of an estimate through two channels. \textbf{The first channel is the bias of the visible estimate}: shrinkage towards the source prior biases weakly measured parts, and the conditional prior transfers this bias to every correlated erased part; we call this transfer \emph{shift propagation}. \textbf{The second channel is the change of the conditional prior itself}, which precision cannot affect. The two channels respond differently to the two resources available to a system designer, precision and target data, and self-masking adds a third component that responds to neither.

\subsection{Main results}\label{sec:results-overview}

Each body part reports a noisy position measurement with information $J_k=G_k(\theta)Y_k$, the product of a pose-dependent persistent gain and a scintillation accumulated over $T$ looks, or is erased by a mechanism that may depend on the pose (Section~\ref{sec:setup}). All rates are set by the lower tail of this \textbf{information profile}. As a preliminary, the Bayes risk decays as $\sigma^{2\min(\beta,mT,1)}$, where $\beta$ and $m$ are the lower-tail exponents of the gain and of the scintillation and $\sigma^2$ is the noise level (Theorem~\ref{thm:exponent}). We write $\beta_J=\min(\beta,mT)$ for the lower-tail exponent of the information and call $\beta_J<1$, which a single look with Rayleigh scintillation already produces, the \textbf{information-limited regime}. Estimators that know only the source prior then incur the following regret on the target population.

\begin{informal}{Result 1 (shift propagation; Theorems~\ref{thm:decomp} and~\ref{thm:minimax})}
For any prior and any erasure mechanism, the difference between the source and target Bayes estimates of an erased part decomposes into a propagated visible shift and a conditional shift. For Gaussian priors and erasure independent of the pose, the propagated part is the shrinkage bias of the visible parts transferred by the conditional gain of the source prior, the matrix that maps the visible pose to the conditional mean of the erased parts, and for shifts within the scale of the prior no learner that knows the source distribution exactly can avoid it without target data, whatever the number of source samples.
\end{informal}

Erased parts thus inherit the regret of the visible parts, amplified by the conditional gain for distal joints such as wrists.

\begin{informal}{Result 2 (joint scaling in the noise level and the target data; Theorems~\ref{thm:exponents} and~\ref{thm:hetero}, Corollary~\ref{cor:joint})}
When the pattern and the information vary across observations, the minimax regret of the propagated bias is the product of a propagation factor, set by the information of the test observation, and an estimation factor, set by the mean information of the $N$ unlabelled target observations. For shifts that preserve the conditional structure it is of order $(\sigma^2)^{\beta_J}/N$, whereas the Bayes risk decays as $(\sigma^2)^{\min(\beta_J,1)}$.
\end{informal}

Result~2 fixes an \textbf{exchange rate}: halving the propagated regret requires either twice the unlabelled target data or $3.01/\beta_J$\,dB of signal-to-noise ratio, more than 3\,dB throughout the information-limited regime, where a higher signal-to-noise ratio also improves robustness no faster than accuracy.

\begin{informal}{Result 3 (the price of self-masking; Proposition~\ref{prop:selfmask} and Theorem~\ref{thm:selfmask})}
A conditional shift confined to the self-masked region cannot be identified from unlabelled data. When erasure is driven by the part of the erased pose that the visible pose does not predict, the minimax regret is the sum of the propagated bias of Result~2 and a \emph{price of self-masking}, proportional to the erasure probability, that depends neither on $N$ nor on $\sigma$.
\end{informal}

Together, the results separate the erased-part regret by the resources that remove it: \emph{the propagated bias yields to both precision and target data, a parametric conditional shift only to target data, and a conditional shift confined to the self-masked region to neither.} The proofs combine lower-tail estimates for the information with a translation structure of the target Bayes estimator, which reduces adaptation to the estimation of a scalar (Appendix~\ref{app:overview}).

We test these predictions on two public mmWave datasets and in a semi-synthetic benchmark that combines real poses with a known information model and an exact Bayes estimator (Section~\ref{sec:experiments}). In the benchmark, the measured exponents follow $\min(\beta_J,1)$ and $\min(\beta_J,2)$, unlabelled target observations remove the regret at the rate $1/N$ with $\sigma$ and $N$ entering as separate factors, and self-masking leaves a floor. On recorded data the risk decays with exponents between 0.26 and 0.46, trained networks fill in erased joints by applying the source conditional prior to their own visible estimates up to 0.7--1.7\% of the squared error, and under a shift within the support of the source their excess risk grows with the noise level at a rate comparable to that of the risk.

\subsection{Related work}\label{sec:related-intro}

Classical Bayesian Cram\'er--Rao bounds \citep{gill1995vantrees} require the prior average of the inverse information to be finite; \citet{wen2026fisher} relate the Bayes risk to a capped bound when information vanishes on a set of positive prior mass. We use their criterion as a tool, and our contribution on this side is the mechanism that sets the exponent. Identification under missingness not at random is characterized through graphical models \citep{mohan2021graphical}, which underlie Proposition~\ref{prop:selfmask}. Appendix~\ref{app:related} discusses these works in detail, together with estimation from intermittent observations \citep{sinopoli2004kalman}, fading channels \citep{laneman2005source}, and learning-based mmWave sensing.

Sections~\ref{sec:setup}--\ref{sec:discussion} present the setting, the risk law, the shift analysis, the experiments, and a discussion; proofs, additional results, and experimental details are in the appendix.

% ==================================================================
\section{Problem Setting: Heterogeneous, Intermittent, Target-Dependent Information}\label{sec:setup}
% ==================================================================

This section formalizes the sensing process without assuming familiarity with radar signal processing; the results depend on three properties of the information rather than on the details of a particular device.

\paragraph{Physical intuition.}
A mmWave radar measures the energy reflected by the body. Because body segments are large relative to a wavelength of a few millimeters, they reflect almost like mirrors: the returned energy depends strongly on the orientation of a segment relative to the sensor, and an occluded segment returns nothing. The energy of a visible segment also fluctuates from frame to frame, because sub-wavelength motion changes the interference between its scattering points (\emph{scintillation}, \citealp{swerling1960probability}), and processing pipelines often discard weak returns by thresholding \citep{richards2005fundamentals}. The information about a body part therefore varies over orders of magnitude across parts and poses and may vanish entirely, in a way that depends on the pose itself. \emph{What matters for learning is therefore not the typical information but the prior mass of poses in which information is weak or absent.}

\paragraph{Sensing model.}
We describe a pose by $\theta=(\theta_1,\dots,\theta_K)\in\R^{3K}$, where $\theta_k$ is the position of body part $k$ relative to a root joint, and write $\pi$ for the prior distribution of poses. In each of $T$ looks (frames, viewpoints, or frequency sub-bands), part $k$ returns power proportional to $G_k(\theta)S_{k,t}$, where the \emph{persistent gain} $G_k(\theta)\ge0$ collects the pose-dependent geometry and the \emph{scintillation} $S_{k,t}\ge0$ is a random factor independent of $\theta$. We summarize the resulting information about part $k$ by
{\small
\begin{equation}\label{eq:info}
J_k \;=\; G_k(\theta)\,Y_k,\qquad Y_k=\sum_{t=1}^{T}S_{k,t},
\end{equation}}
a signal-to-noise multiplier that we treat as observed, because the received energy is available to the sensor, as channel state is known at the receiver of a communication system. A part is either reported or \emph{erased}; we encode this by a mask $M\in\{0,1\}^K$, write $\Vis=\Vis(M)$ and $\Era=\Era(M)$ for the visible and erased parts, and allow the joint law $\PP(M,J\mid\theta)$ of the pattern and the information to depend arbitrarily on the pose. Given $(M,J)$, each visible part yields a noisy position measurement
{\small
\begin{equation}\label{eq:obs}
y_k=\theta_k+\varepsilon_k,\qquad \varepsilon_k\sim\mathcal N\!\big(0,\ \sigma^2J_k^{-1}I_3\big)\ \text{independently},\qquad k\in\Vis ,
\end{equation}}
where $\sigma^2$ is the noise level; the Gaussian form is a tractable surrogate for a part-wise estimator with Fisher information $J_k/\sigma^2$.

Three assumptions fix the structure of the problem. \emph{(A1) Measurement locality:} conditional on $(M,J)$, the observation $y$ depends on $\theta$ only through $\theta_\Vis$, so that an erased part leaves no trace other than its erasure and its effect on $J$. \emph{(A2) Information profile:} the persistent gain has a polynomial lower tail, $\PP_\pi(0<G_k\le x)\asymp x^{\beta}$ as $x\to0$, and the scintillations are i.i.d.\ and independent of $\theta$ with $\PP(S\le s)\asymp s^{m}$; Rayleigh fading corresponds to $m=1$. \emph{(A3) Target-dependent erasure:} $\PP(M,J\mid\theta)$ may depend on the erased coordinates $\theta_\Era$ themselves, as when a wrist is erased because it lies behind the torso (\emph{self-masking} missingness not at random, \citealp{mohan2021graphical}). The quantitative results are proved in the \textbf{linear-Gaussian submodel}, in which the prior is Gaussian and $(M,J)$ is independent of $\theta$, and in a self-masking extension of it.

\paragraph{Learning protocol and prior shift.}
An estimator $f$ maps $(M,J,y)$ to $\R^{3K}$ and is learned from labelled pairs drawn under a \emph{source} prior $\src$. At deployment, poses follow a \emph{target} prior $\tgt$, while the likelihood~\eqref{eq:obs} and the mechanism $\PP(M,J\mid\theta)$ remain unchanged; because the mechanism depends on $\theta$, the distribution of erasure patterns changes with the prior. We call this setting \textbf{prior shift under target-dependent erasure}. With $f^{\pi}=\E_{\pi}[\theta\mid M,J,y]$ the Bayes estimator under a prior $\pi$, we measure the performance of an estimator on the target by its \emph{regret}
{\small
\begin{equation}\label{eq:regret}
\mathcal R(f)\;=\;\E_{\tgt}\|f-\theta\|^2-\E_{\tgt}\|f^{\tgt}-\theta\|^2\;=\;\E_{\tgt}\|f-f^{\tgt}\|^2 ,
\end{equation}}
and write $\mathcal R_\Vis$ and $\mathcal R_\Era$ for the contributions of the visible and the erased coordinates.

% ==================================================================
\section{The Information Profile Sets the Bayes Risk}\label{sec:risk}
% ==================================================================

Cram\'er--Rao bounds predict a risk proportional to $\sigma^2$ when the information is bounded away from zero. Under (A2) the information is arbitrarily small on a set of positive prior mass, and the relevant quantity becomes the risk of the better of two sources of knowledge, the measurement and the prior. For a coordinate $\varphi$ of part $k$ with information $Z=J_k$, we define the \textbf{capped functional}
{\small
\begin{equation}\label{eq:capped}
\Phi(\sigma)\;=\;\E_{\src}\Big[\min\Big(v,\ \frac{\sigma^2}{Z}\Big)\Big],
\end{equation}}
where $v\in[v_-,v_+]$, $v_->0$, is the conditional prior variance of $\varphi$ given the remaining information. In the linear-Gaussian case the posterior variance $(v^{-1}+Z/\sigma^2)^{-1}$ lies between $\tfrac12\min(v,\sigma^2/Z)$ and $\min(v,\sigma^2/Z)$, so $\Phi$ is the Bayes risk up to a factor of two; for nonlinear models, \citet{wen2026fisher} give conditions under which the Bayes risk is of the same order. The order of $\Phi$ is set by how often $Z$ is small.

\begin{theorem}[Exponent separation]\label{thm:exponent}
Let $Z=X\,Y_T$ with $X=G_k(\theta)$ and $Y_T=\sum_{t\le T}S_t$, where $X$ and $(S_t)$ are independent, $\PP(X\le x)\asymp x^{\beta}$, $\PP(S\le s)\asymp s^{m}$ near zero, and $\PP(X=0)=0$. Then, as $\sigma\to 0$,
{\small
\begin{equation}\label{eq:exponent}
\Phi_T(\sigma)\;=\;\E\Big[\min\Big(v,\frac{\sigma^2}{X\,Y_T}\Big)\Big]\;\asymp\;\sigma^{2\min(\beta,\,mT,\,1)}
\end{equation}}
up to logarithmic factors when two or three of the exponents coincide, and this is the order of the Bayes risk in the linear-Gaussian case.
\end{theorem}

The three arguments of the minimum correspond to three mechanisms: $\beta$ measures how much prior mass carries persistently weak information, $mT$ how often scintillation suppresses all $T$ looks at once, and $1$ is the parametric rate. Two consequences recur below. First, the lower-tail exponent of the information is $\beta_J=\min(\beta,mT)$ (Lemmas~\ref{lem:product} and~\ref{lem:sum}), and in the \textbf{information-limited regime} $\beta_J<1$ the exponent of the risk is set by the prior mass of weak information rather than by the measurement noise. Second, averaging looks cannot change this exponent when persistent heterogeneity is the bottleneck.

\begin{corollary}[Diversity shifts the risk curve without changing its slope]\label{cor:shift}
If $\beta<\min(m,1)$, then $\Phi_T(\sigma)\asymp\sigma^{2\beta}$ for every $T\ge1$, and if $\PP(X\le x)$ is regularly varying at zero, $T$ looks shift the risk curve by $d_T=\tfrac{10}{\beta}\log_{10}\big(\E[S^{-\beta}]/\E[Y_T^{-\beta}]\big)$\,dB.
\end{corollary}
 Appendix~\ref{app:risk} adds an exact floor for parts erased in all looks (Proposition~\ref{prop:erasure}) and shows that a threshold relative to the strongest return adds a floor that does not decrease with $\sigma$, whereas a threshold relative to the noise level can be lossless (Proposition~\ref{prop:censor}).

% ==================================================================
\section{Prior Shift: Propagation of Shrinkage Bias to Erased Parts}\label{sec:shift}
% ==================================================================

The Bayes estimator uses the prior in two ways: it shrinks weakly informed visible parts towards the prior, and it fills in erased parts from the conditional prior. Both operations encode the source population and become biased when the population changes. This section decomposes the resulting regret (Section~\ref{sec:decomp}), shows that it is unavoidable without target data (Section~\ref{sec:minimax}), determines its scaling in the noise level and the number of target observations (Sections~\ref{sec:exponents} and~\ref{sec:joint}), and identifies the part that self-masking makes irreducible (Section~\ref{sec:selfmask}).

\subsection{A general decomposition}\label{sec:decomp}

Under (A1), the estimate of an erased part is obtained by averaging the conditional mean of that part, given the visible pose, over the posterior of the visible pose. For an arbitrary mechanism, this conditional mean also accounts for what the erasure and the received energy reveal, and we define the \textbf{erasure-aware conditional mean}
{\small
\begin{equation}\label{eq:condmean}
g^{M,J}_{\pi}(\theta_\Vis)\;=\;\E_\pi[\theta_\Era\mid\theta_\Vis,M,J],
\end{equation}}
which reduces to the ordinary conditional mean when $(M,J)$ does not depend on $\theta_\Era$.

\begin{theorem}[Decomposition of the erased-part shift]\label{thm:decomp}
Under (A1), for any priors $\src,\tgt$ and any mechanism $\PP(M,J\mid\theta)$, writing $\mathcal I=(M,J,y)$ and $\eta^{M,J}=g^{M,J}_{\tgt}-g^{M,J}_{\src}$,
{\small
\begin{equation}\label{eq:decomp}
f^{\src}_\Era-f^{\tgt}_\Era
\;=\;\underbrace{\big(\E_{\src}-\E_{\tgt}\big)\big[g^{M,J}_{\src}(\theta_\Vis)\,\big|\,\mathcal I\big]}_{\text{propagated visible shift}}
\;-\;\underbrace{\E_{\tgt}\big[\eta^{M,J}(\theta_\Vis)\,\big|\,\mathcal I\big]}_{\text{conditional shift}},
\end{equation}}
and consequently $\|f^{\src}_\Era-f^{\tgt}_\Era\|\le\Lip(g^{M,J}_{\src})\,W_1\big(\src(\theta_\Vis\mid\mathcal I),\tgt(\theta_\Vis\mid\mathcal I)\big)+\|\E_{\tgt}[\eta^{M,J}(\theta_\Vis)\mid\mathcal I]\|$.
\end{theorem}

By (A1), $\theta_\Era$ and $y$ are conditionally independent given $(\theta_\Vis,M,J)$, so $f^{\pi}_\Era=\E_\pi[g^{M,J}_\pi(\theta_\Vis)\mid\mathcal I]$, which gives~\eqref{eq:decomp}; the bound follows from Kantorovich--Rubinstein duality \citep{villani2009optimal} (Appendix~\ref{app:decomp}). The first term is the \emph{shift propagation} of Section~\ref{sec:intro}; it vanishes as the visible parts are measured more precisely, because both posteriors of the visible pose then concentrate on the same point. The second, the \emph{conditional shift}, does not decrease with precision (Appendix~\ref{app:decomp}).

\paragraph{The linear-Gaussian case.}
The decomposition becomes an exact identity when the prior is Gaussian and $(M,J)$ is independent of the pose. Let $\src=\mathcal N(\mu,\Sigma)$ and $\tgt=\mathcal N(\mu',\Sigma)$ with $\delta=\mu'-\mu$, fix $(M,J)$, and let $\Nv=\mathrm{diag}(\sigma^2J_k^{-1}I_3)_{k\in\Vis}$ be the noise covariance of the visible parts. Two matrices carry the whole analysis. The \textbf{shrinkage matrix} $\Wv=\Sigma_{\Vis\Vis}(\Sigma_{\Vis\Vis}+\Nv)^{-1}$ determines how far the Bayes estimate of the visible parts moves from the prior mean towards the measurement, so that its complement $I-\Wv=\Nv(\Sigma_{\Vis\Vis}+\Nv)^{-1}$ is the fraction that remains with the prior. The \textbf{conditional gain} $\Kg=\Sigma_{\Era\Vis}\Sigma_{\Vis\Vis}^{-1}$ describes how the conditional prior mean of the erased parts responds to the visible pose. The conditional shift is then the constant vector $\eta=\delta_\Era-\Kg\delta_\Vis$.

\begin{corollary}[Propagation of shrinkage bias]\label{cor:gauss}
In the linear-Gaussian submodel, let $f$ be any estimator, $\Delta_\Vis=f_\Vis-f^{\tgt}_\Vis$ its visible-part deviation from the target Bayes estimator, and $r=f_\Era-\big[\mu_\Era+\Kg(f_\Vis-\mu_\Vis)\big]$ its deviation from the source conditional structure. Then
{\small
\begin{equation}\label{eq:identity}
f_\Era-f^{\tgt}_\Era\;=\;\Kg\,\Delta_\Vis\;-\;\eta\;+\;r .
\end{equation}}
For the source Bayes estimator, $r=0$ and $\Delta_\Vis=-(I-\Wv)\delta_\Vis$, so that $\mathcal R_\Vis=\|(I-\Wv)\delta_\Vis\|^2$ and $\mathcal R_\Era=\|\Kg(I-\Wv)\delta_\Vis+\eta\|^2$.
\end{corollary}

Identity~\eqref{eq:identity} isolates the \textbf{propagated shrinkage bias} $\Kg\Delta_\Vis$, the \textbf{conditional shift} $\eta$, and a \textbf{learning residual} $r$ that measures how far a learned estimator departs from the structure of a Bayes estimator. The first can amplify the visible bias when $\Kg$ has large rows, as for distal joints conditioned on proximal ones.

\subsection{The propagated bias is unavoidable without target data}\label{sec:minimax}

The propagated bias is a property of the source Bayes estimator; the next result shows that no learner can avoid it without target data, however many source samples it has. We consider shifts $\mu'=\mu+t\,(u,\Kg u)$ with a fixed direction $u$ of the visible pose and $|t|\le\rho$. They preserve the conditional structure ($\eta=0$), which makes this class favourable to the learner. Let $\Gv=\Sigma_{\Vis\Vis}+\Nv$ be the covariance of a visible observation, $\lambda_u=u^\top\Gv^{-1}u$ the Fisher information about $t$ carried by one observation, and $w=(I-\Wv)u$ the shrinkage bias per unit of shift.

\begin{theorem}[Minimax regret of erased parts]\label{thm:minimax}
In the linear-Gaussian submodel with fixed $(M,J)$, consider learners that know $(\mu,\Sigma,\Nv)$ and observe $N$ unlabelled target observations in addition to the test observation. Then
{\small\[
\frac18\,\|\Kg w\|^2\min\!\Big(\rho^2,\ \frac{1}{(N+1)\lambda_u}\Big)
\;\le\;\inf_{f}\ \sup_{|t|\le\rho}\ \mathcal R_\Era(f)
\;\le\;\|\Kg w\|^2\min\!\Big(4\rho^2,\ \frac{1}{(N+1)\lambda_u}\Big),
\]}
and the same bounds hold for $\mathcal R_\Vis$ with $\Kg w$ replaced by $w$. The ratio of the two minimax regrets is exactly the \textbf{amplification ratio} $\kappa(u)=\|\Kg w\|^2/\|w\|^2$, and the ratio per erased and per visible part is $\bar\kappa(u)=\kappa(u)\,|\Vis|/|\Era|$, independently of $N$ and $\rho$.
\end{theorem}

\begin{proofof}{Proof sketch}
Under the shift $t$, the target Bayes estimator is the source Bayes estimator translated by $t\,w$ on the visible parts and by $t\,\Kg w$ on the erased parts, so learning the target Bayes estimator reduces to estimating the scalar $t$. Le Cam's two-point method \citep{tsybakov2009introduction} gives the lower bound, and a truncated generalized least-squares estimate of $t$ followed by the translation attains the upper bound (Appendix~\ref{app:minimax}).
\end{proofof}

For shifts within the scale of the prior, $\rho^2\lesssim1/\lambda_u$, the lower bound with $N=0$ is of the order of the regret $\rho^2\|\Kg w\|^2$ of the source Bayes estimator and does not depend on the number of source samples: \emph{the propagated bias stems from the shift, not from insufficient training data}. Unlabelled target data remove it at rate $1/N$ by estimating the shift of the visible pose and propagating the correction through $\Kg$, and the per-part ratio $\bar\kappa(u)$ can exceed one. Adaptation from a representation that has already been shrunk towards the source prior can lose the information required to estimate the shift (Corollary~\ref{cor:repr}, Appendix~\ref{app:minimax}).

\subsection{Accuracy and robustness improve at different rates}\label{sec:exponents}

Because $I-\Wv$ decreases as measurements become more precise, the propagated bias decreases with the signal-to-noise ratio, at a rate that is again set by the information profile. The key ingredient is that the regret involves the \emph{square} of the shrinkage complement, $\E[(\sigma^2/(\sigma^2+vJ))^2]\asymp(\sigma^2)^{\min(\beta_J,2)}$, whereas the risk involves its first power (Lemma~\ref{lem:moments}).

\begin{theorem}[Separation of accuracy and robustness exponents]\label{thm:exponents}
In the linear-Gaussian submodel with all parts reported, independent coordinates of prior variance $v$, and information $J_k$ drawn independently across parts with lower-tail exponent $\beta_J$, the Bayes risk and the regret of the source Bayes estimator under a mean shift $\delta\ne0$ satisfy
{\small\[
\E\|f^{\src}-\theta\|^2\asymp(\sigma^2)^{\min(\beta_J,1)},\qquad \mathcal R(f^{\src})\asymp(\sigma^2)^{\min(\beta_J,2)},
\]}
up to logarithmic factors at $\beta_J\in\{1,2\}$. The same exponents hold for correlated priors $v_-I\preceq\Sigma\preceq v_+I$ (Theorem~\ref{thm:corr}).
\end{theorem}

For erased parts, the propagated term inherits the same exponent: under a rank condition on $\Kg$, $\E\|\Kg(I-\Wv)\delta_\Vis\|^2$ is of order $(\sigma^2)^{\beta_J}$ for $\beta_J<2$, so the erased-part regret converges to the conditional shift $\|\eta\|^2$ as $\sigma\to0$ (Proposition~\ref{prop:erasedexp}). In the information-limited regime $\beta_J<1$, \emph{the risk and the regret share the exponent $\beta_J$}: increasing the signal-to-noise ratio improves robustness to a population change no faster than it improves accuracy. Only in the measurement-limited regime $\beta_J>1$, which requires $\beta>1$ and diversity $mT>1$, does the regret decrease faster than the risk, with an exponent up to twice as large.

\subsection{Noise level and target data enter the regret as separate factors}\label{sec:joint}

Theorems~\ref{thm:minimax} and~\ref{thm:exponents} describe the regret as a function of $N$ with fixed information and as a function of $\sigma$ without target data. In a sensor both vary at once, and the information differs between observations. Because the translation structure persists observation by observation, the regret should separate into \emph{how strongly the test observation propagates a shift}, which depends on its own information, and \emph{how precisely the unlabelled observations estimate the shift}, which depends on theirs.

Let the pattern and the information $\xi=(M,J)$ of each observation be drawn independently from a common distribution that depends neither on $\theta$ nor on the shift, and let $\xi$ be observed. Write $\Gamma(\xi)$, $W(\xi)$, and $K(\xi)$ for the matrices $\Gv$, $\Wv$, and $\Kg$ of pattern $M$ and information $J$. For shifts $\mu'=\mu+t\,u$ with an arbitrary direction $u\in\R^{3K}$ and $|t|\le\rho$, define the shrinkage bias per unit of shift and its erased-part counterpart,
{\small
\begin{equation}\label{eq:sens}
w(\xi)=(I-W(\xi))\,u_\Vis,\qquad c(\xi)=\big(u_\Era-K(\xi)u_\Vis\big)+K(\xi)\,w(\xi),
\end{equation}}
together with the Fisher information $\lambda(\xi)=u_\Vis^\top\Gamma(\xi)^{-1}u_\Vis$ carried by one observation, its mean $\bar\lambda=\E\lambda(\xi)$, and its supremum $\lambda_\infty$. The vector $c(\xi)$ contains the propagated bias $K(\xi)w(\xi)$ and, when $u_\Era\ne K(\xi)u_\Vis$, the conditional shift per unit of $t$.

\begin{theorem}[Minimax regret under heterogeneous information]\label{thm:hetero}
In the linear-Gaussian submodel with $\xi$ as above, consider learners that know $(\mu,\Sigma,\sigma)$ and the law of $\xi$ and observe $N$ unlabelled target observations. With $A_\Era=\E\|c(\xi)\|^2$ and $p_*=\bar\lambda/(2\lambda_\infty)$,
{\small\[
\frac18\,A_\Era\min\!\Big(\rho^2,\ \frac{1}{\lambda_\infty+N\bar\lambda}\Big)
\;\le\;\inf_{f}\ \sup_{|t|\le\rho}\ \mathcal R_\Era(f)
\;\le\;A_\Era\min\!\Big(\rho^2,\ 4\rho^2e^{-Np_*/8}+\frac{4}{Np_*\bar\lambda}\Big),
\]}
and the same bounds hold for $\mathcal R_\Vis$ with $A_\Era$ replaced by $A_\Vis=\E\|w(\xi)\|^2$.
\end{theorem}

\begin{proofof}{Proof sketch}
The two-point argument is applied conditionally on the information of the test observation; because the unlabelled $\xi_i$ have the same law under both hypotheses, the chain rule for the Kullback--Leibler divergence replaces their information by its mean $\bar\lambda$. A truncated, information-weighted least-squares estimate of $t$ and a Chernoff bound on the number of informative observations give the upper bound (Appendix~\ref{app:minimax}).
\end{proofof}

The bounds are products of a \textbf{propagation factor} $A_\Era$, set by the information of the test observation and the conditional gain, and an \textbf{estimation factor}, set by the information $\bar\lambda$ of an unlabelled observation. As $\sigma$ decreases, the first vanishes at the rate of Section~\ref{sec:exponents}, whereas $\lambda(\xi)$ increases to its noiseless value $\lambda_0=u_\Vis^\top\Sigma_{\Vis\Vis}^{-1}u_\Vis$, so that the second remains bounded.

\begin{corollary}[Joint scaling in the noise level and the number of target observations]\label{cor:joint}
Suppose that the pattern is fixed, that the conditions of Proposition~\ref{prop:erasedexp} hold with $u_\Vis$ in place of $\delta_\Vis$ and $\beta_J<2$, that the information is drawn independently across observations, and that $u_\Era=\Kg u_\Vis$. Then there exist $\sigma_0$, $N_0$, and constants $0<c_1\le c_2$ independent of $\sigma$ and $N$ such that, for all $\sigma\le\sigma_0$ and $N\ge N_0$,
{\small\[
c_1\,\frac{(\sigma^2)^{\beta_J}}{N}\;\le\;\inf_{f}\ \sup_{|t|\le\rho}\ \mathcal R_\Era(f)\;\le\;c_2\,\frac{(\sigma^2)^{\beta_J}}{N}.
\]}
\end{corollary}

Corollary~\ref{cor:joint} fixes an \textbf{exchange rate} between the two resources: halving the regret requires either doubling $N$ or reducing $\sigma^2$ by the factor $2^{1/\beta_J}$, that is, raising the signal-to-noise ratio by $10\log_{10}(2)/\beta_J\approx3.01/\beta_J$\,dB, about 7.5\,dB at $\beta_J=0.4$. \emph{Unlabelled target data are therefore the more effective of the two means precisely in the information-limited regime that is generic for mmWave sensing.} When the shift changes the conditional structure, the propagation factor converges instead to $\E\|u_\Era-K(\xi)u_\Vis\|^2>0$ as $\sigma\to0$, so this component yields to target data but not to precision. The product structure is not specific to the Gaussian model: for any regular one-parameter shift family and any mechanism, including pose-dependent ones, the local asymptotic minimax regret is the mean squared sensitivity of the target Bayes estimator to the shift divided by $N$ times the Fisher information of one observation (Proposition~\ref{prop:lan}). When the information depends on the pose, an adaptation step that uses $J$ as an exogenous precision weight is then no longer consistent.

\subsection{Self-masking limits what target data can correct}\label{sec:selfmask}

Theorems~\ref{thm:minimax} and~\ref{thm:hetero} show that the part of a shift expressed in the visible pose, together with a parametric change of the conditional structure, can be learned from unlabelled target data when erasure does not depend on the pose. Under self-masking erasure the remaining part may not be learnable, because the values of $\theta_\Era$ that cause erasure are precisely those that are never observed. For arbitrary priors, two target priors that differ only in the self-masked region induce the same distribution of observations, so that every estimator incurs a regret of at least $\tfrac14\PP(M_\Era=0)D^2$ when their erasure-aware conditional means differ by $D$, for any number of unlabelled observations (Proposition~\ref{prop:selfmask}, Appendix~\ref{app:selfmask}), an instance of the non-identifiability of self-masking missingness \citep{mohan2021graphical}. This floor does not give the rate of the identifiable part. Both the floor and the rate can be determined when erasure is driven by the \textbf{innovation} of the erased block, the part of $\theta_\Era$ that the visible pose does not predict: $\theta_\Era=\mu_\Era+\Kg(\theta_\Vis-\mu_\Vis)+\varepsilon$ with $\varepsilon$ independent of $\theta_\Vis$, and $\Era$ is erased exactly when $\varepsilon\notin\mathcal A$, while the parts in $\Vis$ are always reported with information $\xi$ as in Theorem~\ref{thm:hetero}. The target class shifts the visible pose to $\mathcal N(\mu_\Vis+t\,u_\Vis,\Sigma_{\Vis\Vis})$ with $|t|\le\rho$, keeps the structural equation and the law of $\varepsilon$ on $\mathcal A$, and replaces the law of $\varepsilon$ outside $\mathcal A$ by any law of the same mass $q=\PP(\varepsilon\notin\mathcal A)$ whose mean lies in a set $\mathcal H$ of diameter $D$. The regret is measured on erased instances, $\mathcal R_\Era(f)=\E[\|f_\Era-f^{\tgt}_\Era\|^2\,\mathbf 1\{M_\Era=0\}]$.

\begin{theorem}[Minimax regret under innovation self-masking]\label{thm:selfmask}
In this submodel, let $A=\E\|\Kg w(\xi)\|^2$ and let $\bar\lambda$, $p_*$ be as in Theorem~\ref{thm:hetero} for the visible parts. Then
{\small\[
\max\Big\{\frac q8\,A\min\!\Big(\rho^2,\frac{1}{(N+1)\lambda_0}\Big),\ \frac q4\,D^2\Big\}
\;\le\;\inf_f\ \sup_{t,\,\mathcal H}\ \mathcal R_\Era(f)
\;\le\;2q\,A\min\!\Big(\rho^2,\ 4\rho^2e^{-Np_*/8}+\frac{4}{Np_*\bar\lambda}\Big)+q\,D^2 .
\]}
\end{theorem}

\begin{proofof}{Proof sketch}
On the erasure event, which is independent of the visible pose, the target Bayes estimator is $\mu_\Era+\Kg(f^{t}_\Vis-\mu_\Vis)+h$, with $h$ the mean of $\varepsilon$ outside $\mathcal A$. The observations do not depend on $h$, which gives the second lower bound; the data-processing inequality bounds the information of an observation by $\lambda_0$, which gives the first; and the estimator of Theorem~\ref{thm:hetero} with the Chebyshev centre of $\mathcal H$ attains the upper bound (Appendix~\ref{app:selfmask}).
\end{proofof}

The first term is the propagated bias, which decreases at the rate $1/N$ and with $\sigma$ at the exponent of Section~\ref{sec:exponents}; since $\bar\lambda\to\lambda_0$ as $\sigma\to0$, the bounds then differ only by constants. The second term is the \textbf{price of self-masking}, proportional to the erasure probability and to the size of the class of indistinguishable conditional shifts, and \emph{it depends neither on the number of target observations nor on the noise level}. This completes the separation of the erased-part regret by the resources that remove it: the propagated bias yields to precision and to target data, a parametric conditional shift under pose-independent erasure only to target data, and a conditional shift confined to the self-masked region to neither.

\paragraph{Scope and testable predictions.}
Theorem~\ref{thm:decomp} and Proposition~\ref{prop:selfmask} hold for arbitrary priors and mechanisms, the remaining results in the linear-Gaussian submodel or its self-masking extension. A learned estimator may in addition misread measurements of configurations absent from the source data; these \textbf{coverage failures} do not involve the prior and are not described by the theory. The results lead to four predictions: (i) if a trained network approximates the source Bayes estimator, its learning residual $r$ in~\eqref{eq:identity} is small; (ii) its excess error on erased joints is then dominated by the propagated term $\Kg\Delta_\Vis$, with amplification increasing along kinematic chains; (iii) the risk exponent follows the capped functional, the regret exponent follows $\min(\beta_J,2)$, and with target data the regret factorizes in $\sigma$ and $N$; and (iv) under self-masking, unlabelled target data leave a floor on erased parts.

% ==================================================================
\section{Experiments}\label{sec:experiments}
% ==================================================================

The experiments examine the four predictions on recorded data and, where an exact comparison is required, in a semi-synthetic benchmark with an exact Bayes estimator. Full results are in Appendix~\ref{app:more} and details in Appendix~\ref{app:exp}.

\subsection{Setup}\label{sec:exp-setup}

\emph{mmRadPose} \cite{engel2025advanced} provides raw 60\,GHz radar samples for twelve subjects at three body orientations, to which we added noise that attenuates the signal-to-noise ratio by $L\in\{0,3,\dots,30\}$\,dB (relative noise variance $s^2$). \emph{M4Human} \cite{fan2026m4human} provides radar intensity volumes for twenty subjects and fifty actions, thresholded relative to the strongest return of each frame, so that weakly reflecting joints frequently vanish; for analysis only, we label a joint as erased when the intensity near its labelled position is zero. We trained convolutional networks with the squared loss, whose population minimizer is the posterior mean, on subject-disjoint splits, either on a \emph{source} subset or on a random subset of the same size, the \emph{control}, and evaluated both on the same frames of a \emph{target} domain. On M4Human the source restricts the actions to in-place actions or the body orientation to below $30^\circ$ (targets: actions in which subjects move through the room, orientations of at least $60^\circ$); on mmRadPose it restricts or reweights the three orientations. Because the target Bayes estimator of recorded data is unknown, we use the control as its proxy and report the \textbf{excess risk relative to the control}, the difference between the squared errors of the source-trained network and of the control on the same target frames, which approximates the regret~\eqref{eq:regret} when the control is close to the target Bayes estimator. The \textbf{semi-synthetic benchmark} draws poses from a kernel-smoothed empirical prior over 30{,}000 M4Human training poses and the information of each joint as $J=G_0S$ with $\PP(G_0\le x)=x^{\beta}$ and either Rayleigh ($S\sim\mathrm{Exp}(1)$) or no scintillation, and it erases limb joints that lie behind the torso (self-masking); the posterior is a Gaussian mixture, so the Bayes estimator is exact. M4Human results are means $\pm$ standard deviations over three seeds.

\subsection{The capped functional describes the risk}\label{sec:exp-risk}

In the benchmark, the capped functional $3\,\E\min(v,\sigma^2/J)$, with one constant $v$ fitted for each $\beta$, agrees with the exact Bayes risk of visible joints within 10\% for $\sigma\le1$\,cm, and the local slopes of the two coincide to two decimals (Table~\ref{tab:capped}, Appendix~\ref{app:more-risk}). \textbf{On recorded data the risk decreases at a rate well below the parametric one}: fitting $\mathrm{err}^2=A_0^2+A_1^2s^{2\gamma}$ for each joint of mmRadPose gave median exponents between 0.26 and 0.46 for every assumed native noise level within a factor of ten of the estimate, and averaging up to eight frames shifted the risk curve without changing its exponent, as Corollary~\ref{cor:shift} predicts (Appendix~\ref{app:more-risk}).

\subsection{Learned estimators behave as linear source-conditional estimators}\label{sec:exp-propagation}

Table~\ref{tab:propagation} tests predictions (i) and (ii) on M4Human. On the target domain, the outputs of the networks for erased joints coincide with $\mu_\Era+\Kg(f_\Vis-\mu_\Vis)$, the source conditional prior at their own visible estimates, up to 1.7\% (action shift) and 0.7\% (orientation shift) of their squared error, against 3.0\% and 5.3\% for the conditional structure of the \emph{target} prior. \textbf{The networks thus fill in erased joints as the source Bayes estimator of the linear-Gaussian submodel does.} Because $r$ is small, the excess error on erased joints splits as in~\eqref{eq:identity}: the transmitted visible-part error contributes 1.04 and 1.14 of the total and the conditional term 0.07 and 0.24, the larger value for the orientation shift being consistent with $\eta\ne0$. The per-part amplification ratio increases from shoulders to elbows to wrists and exceeds one for elbows and wrists, so an erased wrist inherits a larger error than the average visible joint (further controls in Appendix~\ref{app:more-prop}).

\begin{table}[t]
  \caption{Linear source-conditional structure of the trained networks (M4Human, target domains, three seeds). \emph{Residual}: share of the squared error of erased joints not explained by a conditional prior applied to the network's own visible estimates; \emph{amplification}: transmitted squared error of an erased joint over the mean squared error of a visible joint.}
  \label{tab:propagation}
  \vskip 0.05in
  \footnotesize
  \centering
  \setlength{\tabcolsep}{3pt}
  \begin{adjustbox}{max width=\linewidth,center}
  \begin{tabular}{@{}l|cc@{}}
    \Xhline{1.2pt}
    \toprule
    Quantity & Action shift & Orientation shift \\
    \midrule
    \multicolumn{3}{@{}l}{\emph{Learning residual $\|r\|^2/\|f_\Era-\theta_\Era\|^2$}} \\
    \rowcolor{oursbg}
    \quad \textbf{Conditional structure of the source prior} & $\mathbf{0.017}\pm0.001$ & $\mathbf{0.007}\pm0.000$ \\
    \quad Conditional structure of the target prior & $0.030\pm0.001$ & $0.053\pm0.002$ \\
    \multicolumn{3}{@{}l}{\emph{Share of the erased-joint excess}} \\
    \rowcolor{oursbg}
    \quad \textbf{Transmitted through $\Kg$} & \textbf{1.04} & \textbf{1.14} \\
    \quad Conditional term & 0.07 & 0.24 \\
    \quad Cross term & $-0.13$ & $-0.38$ \\
    \multicolumn{3}{@{}l}{\emph{Per-part amplification}} \\
    \quad Shoulders & 0.87 & 0.87 \\
    \quad Elbows & 1.96 & 3.88 \\
    \quad Wrists & \textbf{4.01} & \textbf{5.45} \\
    \bottomrule
  \end{tabular}
  \end{adjustbox}
  \par\vspace{2pt}{\scriptsize Shaded: structure predicted by Corollary~\ref{cor:gauss} for the source Bayes estimator; bold: smallest residual, dominant component of the excess, and largest amplification.\par}
  \vskip -0.1in
\end{table}

\subsection{Accuracy and robustness exponents}\label{sec:exp-exponents}

\textbf{The separation of exponents holds for the exact Bayes estimator in all three regimes.} Without scintillation, $\beta_J=\beta$, and Table~\ref{tab:exponents} shows that the risk exponent saturates at one while the regret exponent continues to grow up to two, as predicted by $\min(\beta_J,1)$ and $\min(\beta_J,2)$. These results are obtained with a correlated, multimodal prior and self-masking erasure, which are more general than the assumptions of Theorem~\ref{thm:exponents}, and they persist when the information depends on the orientation of each segment (Appendix~\ref{app:more-exp}).

\begin{table}[t]
  \caption{Risk and regret exponents of the exact Bayes estimator (semi-synthetic benchmark without scintillation, so that $\beta_J=\beta$; local slopes with respect to $\log\sigma^2$ for $\sigma\in[0.03,0.5]$\,cm). Predictions from Theorem~\ref{thm:exponents}.}
  \label{tab:exponents}
  \vskip 0.05in
  \footnotesize
  \centering
  \setlength{\tabcolsep}{3pt}
  \begin{adjustbox}{max width=\linewidth,center}
  \begin{tabular}{@{}l|cc|cc@{}}
    \Xhline{1.2pt}
    \toprule
     & \multicolumn{2}{c|}{Risk exponent} & \multicolumn{2}{c}{Regret exponent} \\
    Information profile & $\min(\beta_J,1)$ & Measured & $\min(\beta_J,2)$ & Measured \\
    \midrule
    \rowcolor{oursbg}
    \multicolumn{5}{@{}l}{\emph{Information-limited regime ($\beta_J<1$)}} \\
    \rowcolor{oursbg}
    \quad $\beta=0.4$ & 0.4 & 0.40 & 0.4 & 0.38--0.40 \\
    \multicolumn{5}{@{}l}{\emph{Measurement-limited regime ($\beta_J>1$)}} \\
    \quad $\beta=1.5$ & 1.0 & 1.00 & 1.5 & \textbf{1.38--1.68} \\
    \quad $\beta=3.0$ & 1.0 & 1.00 & 2.0 & \textbf{1.94--2.00} \\
    \bottomrule
  \end{tabular}
  \end{adjustbox}
  \par\vspace{2pt}{\scriptsize Shaded: regime in which risk and regret share the exponent $\beta_J$, generic for mmWave sensing; bold: regret exponents that exceed the risk exponent.\par}
  \vskip -0.1in
\end{table}

\begin{figure}[t]
\centering
\includegraphics[width=\linewidth]{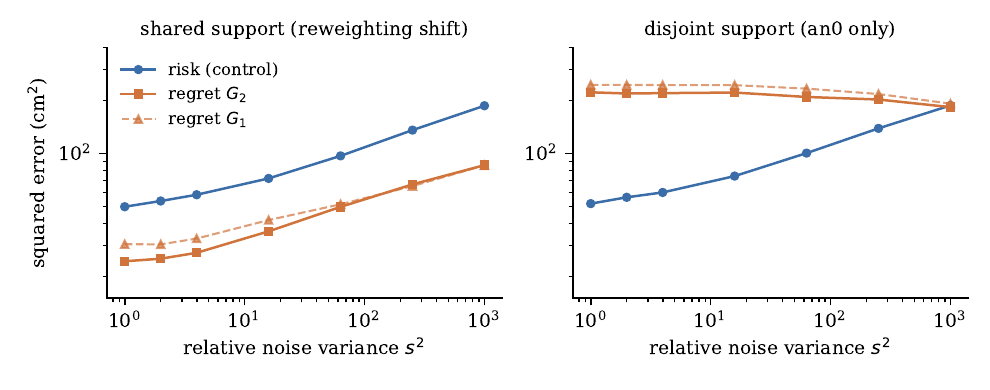}
\caption{Excess risk relative to the control on mmRadPose (target orientations an1, an2) against the relative noise variance $s^2$. Left: source covers the target (all an0 and 10\% of an1, an2). Right: an0 only. $G_1$: difference of squared errors; $G_2$: squared difference of outputs.}
\label{fig:support}
\end{figure}

\textbf{On recorded data, the excess risk grows with the noise level at a rate comparable to that of the risk when the source covers the target.} For mmRadPose, Theorem~\ref{thm:exponents} predicts that the regret grows with the noise level at the rate of the risk. We used a source that keeps all frames of one orientation and 10\% of the frames of the other two, so that the target orientations remain within the support of the source prior. The excess risk increases from $29.0\pm1.2$ to $80.4\pm6.0$\,cm$^2$ per coordinate between $L=0$ and 30\,dB (Figure~\ref{fig:support}, left), with a fitted exponent of $0.23\pm0.04$ against $0.33\pm0.01$ for the risk of the control (three seeds; bootstrap intervals over recordings in Appendix~\ref{app:more-exp}). A control trained on a uniform subset with the same number of target-orientation frames, and hence without a prior shift, has an excess that does not grow with the noise level (exponent 0.05), so the growth is attributable to the prior shift. \emph{Increasing the signal-to-noise ratio thus improves robustness to this population change at a rate comparable to, and slightly below, the rate at which it improves accuracy.}

\paragraph{Where the prediction stops applying.}\label{sec:exp-scope}
With a source that contains no frames of the target orientations, the excess risk is four to five times the risk of the control and does not grow with the noise level (Figure~\ref{fig:support}, right). Since shrinkage bias increases with the noise, this excess indicates a coverage failure. The same contrast appears on M4Human: relative to an empirical-prior Bayes estimator exposed to the same shift, the part of the excess not explained by prior shift is $0.26\pm0.01$ for the orientation shift but $0.71\pm0.03$ for the action shift, in which subjects move through the room (Appendix~\ref{app:scope}).

\subsection{What limits adaptation}\label{sec:exp-adaptation}

\textbf{Unlabelled target data remove the regret at rate $1/N$, and self-masking erasure leaves a floor.} In the benchmark, with the source prior translated by the difference $\delta_0$ of the mean poses of two orientation domains ($\|\delta_0\|=79.6$\,cm) and $\sigma=4$\,cm, we translated the prior of the exact Bayes estimator by a precision-weighted estimate of the shift from $N$ unlabelled target observations. When erasure does not depend on the pose, the regret decreases from 141 to 0.17\,cm$^2$ for visible joints and from 422 to 0.45\,cm$^2$ for erased joints as $N$ increases from 4 to 4{,}096, with fitted slopes of $-1.00$ and $-1.01$ in $\log N$. Under self-masking erasure, the same correction levels off at 1.82 and 8.50\,cm$^2$, eleven and nineteen times higher, because the visible observations of a part are selected by the erasure mechanism, the selection effect that Section~\ref{sec:selfmask} formalizes. The regret of networks trained on the source does not decrease with the number of source samples either (Appendix~\ref{app:more-adapt}), as Theorem~\ref{thm:minimax} predicts.

\textbf{The noise level and the number of target observations enter the regret as separate factors.} For $\sigma$ between 0.06 and 8\,cm, $N$ between 64 and 4{,}096, and $\beta_J\in\{0.4,1.5\}$, the regret decreased with $N$ with slopes between $-0.89$ and $-1.09$ at every noise level, its ratio to the squared error of the estimated shift (an empirical propagation factor) varied across $N$ by at most 1\% for the directional estimate of Theorem~\ref{thm:hetero}, and an additive model for $\log$ regret in $\sigma$ and $N$ explains at least 99.7\% of its variance. The local slope of the propagation factor in $\log\sigma^2$ reaches 0.41 to 0.42 at the smallest noise levels for $\beta_J=0.4$, as Corollary~\ref{cor:joint} predicts. The factorization persists when the information depends on the pose, but a precision-weighted estimate of the shift then becomes biased, and a method of moments that models the mechanism restores the rate $1/N$ (Appendix~\ref{app:more-adapt}).

\textbf{On recorded shifts, unlabelled data correct the low-order part of the shift, up to a selection bias on erased parts.} With the empirical M4Human priors, recorded erasure patterns, and a Gaussian surrogate measurement, translating the prior to the target mean removes about 40\% of the regret under the orientation shift, and matching the first two moments 63\% to 87\%. With the translation estimated from unlabelled observations, visible joints recover almost all of this part, whereas erased joints retain a selection bias; under the action shift neither correction helps (Appendix~\ref{app:more-adapt}, which also reports adaptation from network outputs).

% ==================================================================
\section{Discussion and Open Problems}\label{sec:discussion}
% ==================================================================

The results rest on a single structural fact: when a part of the pose is weakly measured or not measured at all, its estimate is borrowed from the prior. \textbf{For sensing}, the theory suggests that in the information-limited regime more power or frame averaging moves an estimator along a risk curve whose slope is fixed by the persistent gain, whereas additional viewpoints can change the exponent. \textbf{For learning}, unlabelled target data are the cheaper resource in this regime, each halving of the propagated regret costing 6.5 to 11.6\,dB if the risk exponents measured on mmRadPose are taken as estimates of $\beta_J$, and adaptation should act on raw observations rather than on representations shrunk towards the source prior (Corollary~\ref{cor:repr}) and should model the dependence of the information on the pose (Proposition~\ref{prop:lan}).

\paragraph{Scope.} The minimax rates are proved in the linear-Gaussian submodel and its self-masking extension; the semi-synthetic experiments show that the rates persist for a multimodal prior with self-masking erasure and pose-dependent information, while the linear identity of Corollary~\ref{cor:gauss} does not, so the Gaussian results describe the rates and the structure of the regret rather than its exact form. For nonlinear sensing models, the risk law rests on the criterion of \citet{wen2026fisher}, whose conditions we have not verified for the mmWave model, and the prior-shift analysis does not describe coverage failures (Appendix~\ref{app:scope}).

\paragraph{Open problems.} The most consequential concerns coverage: under the action shift about 70\% of the regret is not explained by prior shift, which indicates that the map from radar observations to pose, learned from source data, fails outside their support; a theory would treat this map as an unknown function learned under covariate shift from partially observed targets. Further problems are a non-asymptotic product structure for pose-dependent information and the price of self-masking when erasure also depends on the visible pose (Appendix~\ref{app:scope}).

\paragraph{Conclusion.} In millimeter-wave pose sensing, the risk of an estimator and its sensitivity to a change of population are both governed by how the information about each part is distributed across poses. The bias induced by a prior shift propagates from measured to imputed parts, and the resulting regret separates into a component removed by precision and by target data at an explicit exchange rate, a component removed only by target data, and a price of self-masking removed by neither.

\bibliographystyle{plainnat}
\bibliography{example_paper}

\appendix

% ==================================================================
\section{Overview of the Proofs}\label{app:overview}
% ==================================================================

This section summarizes the main ideas of the proofs that follow. The risk law combines lower-tail estimates for products and sums of independent variables with the asymptotics of the capped functional, and it uses Breiman's lemma \citep{breiman1965limit} for the exact diversity shift. The decomposition of Result~1 (Theorem~\ref{thm:decomp}) follows from the conditional independence of the observation and the erased coordinates given the visible pose and the erasure pattern, together with Kantorovich--Rubinstein duality \citep{villani2009optimal}; in the linear-Gaussian case it becomes an identity because the conditional mean is affine. The lower bound of Result~1 (Theorem~\ref{thm:minimax}) rests on a translation structure: under a shift that preserves the conditional structure, the target Bayes estimator differs from the source Bayes estimator by a deterministic translation proportional to $\Kg(I-\Wv)u$, which reduces the problem to estimating a scalar and allows a two-point argument \citep{tsybakov2009introduction}. When the information varies across observations, we apply the argument conditionally on the information of the test observation and use the chain rule for the Kullback--Leibler divergence to replace the information of the unlabelled observations by its mean; a Chernoff bound on the number of informative observations gives the matching upper bound, and the monotonicity of the per-observation information in the noise level separates the two factors. Outside the Gaussian model, a van Trees inequality in which the score is weighted by the sensitivity of the target Bayes estimator to the shift yields the local asymptotic version of the product structure, and under self-masking the data-processing inequality allows the two-point argument for the identifiable part to be combined with a non-identifiability construction for the remaining part. For correlated priors, Theorem~\ref{thm:exponents} requires lower bounds on the regret that do not degrade with the conditioning of $\Sigma$ in the exponent; we obtain them from Schur complements on the event that a single part has low information while all others are well measured, which also identifies this event as the one that dominates the regret.

% ==================================================================
\section{Proofs for Section~\ref{sec:risk}}\label{app:risk}
% ==================================================================

Throughout, $F_X$ denotes the distribution function of a nonnegative random variable $X$, and $a\asymp b$ means that $a/b$ is bounded above and below by positive constants as the relevant parameter tends to zero.

\begin{lemma}[Lower tail of a product]\label{lem:product}
Let $X,Y\ge0$ be independent with $c_1x^{\beta}\le F_X(x)\le c_2x^{\beta}$ for $0<x\le x_0$ and $c_1y^{\alpha}\le F_Y(y)\le c_2y^{\alpha}$ for $0<y\le y_0$. Then, as $t\to 0$, $\PP(XY\le t)\asymp t^{\min(\alpha,\beta)}$ if $\alpha\ne\beta$, and $\PP(XY\le t)\asymp t^{\alpha}\log(1/t)$ if $\alpha=\beta$.
\end{lemma}

\begin{proof}
By symmetry we may assume $\alpha\le\beta$. For the upper bound, let $C=\max(c_2,y_0^{-\alpha})$, so that $F_Y(y)\le Cy^{\alpha}$ for all $y>0$. Then
\[
\PP(XY\le t)=\E F_Y(t/X)\le \PP(X\le t)+C\,t^{\alpha}\,\E\big[X^{-\alpha}\mathbf 1\{X>t\}\big].
\]
The first term is at most $c_2t^{\beta}\le c_2t^{\alpha}$ for $t\le1$. Integration by parts gives
\[
\E\big[X^{-\alpha}\mathbf 1\{t<X\le x_0\}\big]\le x_0^{-\alpha}+\alpha c_2\int_t^{x_0}x^{\beta-\alpha-1}\,dx,
\]
and $\E[X^{-\alpha}\mathbf 1\{X>x_0\}]\le x_0^{-\alpha}$. The integral is bounded if $\alpha<\beta$ and equals $\log(x_0/t)$ if $\alpha=\beta$. For the lower bound, if $t/x_0\le y_0$ then $\PP(XY\le t)\ge F_X(x_0)F_Y(t/x_0)\ge c_1F_X(x_0)x_0^{-\alpha}t^{\alpha}$. If $\alpha=\beta$, let $a=t/y_0$; then $\PP(XY\le t)\ge c_1t^{\alpha}\E[X^{-\alpha}\mathbf 1\{a<X\le x_0\}]$, and integration by parts gives $\E[X^{-\alpha}\mathbf 1\{a<X\le x_0\}]\ge\alpha c_1\log(x_0/a)-c_2$.
\end{proof}

\begin{lemma}[Lower tail of a sum]\label{lem:sum}
If $S_1,\dots,S_T$ are i.i.d.\ with $c_1s^{m}\le F_S(s)\le c_2s^{m}$ for $0<s\le s_0$, then $c_1^T(y/T)^{mT}\le\PP(\sum_tS_t\le y)\le c_2^Ty^{mT}$ for $0<y\le s_0$.
\end{lemma}

\begin{proof}
The event $\{\sum_tS_t\le y\}$ is contained in $\bigcap_t\{S_t\le y\}$ and contains $\bigcap_t\{S_t\le y/T\}$; independence gives both bounds.
\end{proof}

\begin{lemma}[Asymptotics of the capped functional]\label{lem:capped}
Let $Z\ge0$ with $\PP(Z=0)=0$ and $F_Z(z)\asymp z^{\alpha}L(z)$ for $0<z\le z_0$, where $L(z)\in\{1,\log(1/z)\}$. Then $\Phi(\sigma)=\E\min(v,\sigma^2/Z)$ satisfies $\Phi(\sigma)\asymp\sigma^{2\alpha}L(\sigma^2)$ if $\alpha<1$, $\Phi(\sigma)\asymp\sigma^2\log(1/\sigma)L(\sigma^2)$ if $\alpha=1$, and $\Phi(\sigma)\asymp\sigma^2$ if $\alpha>1$.
\end{lemma}

\begin{proof}
By the tail-integral formula and the substitution $u=\sigma^2/s$,
\[
\Phi(\sigma)=\int_0^{v}\PP(\sigma^2/Z>s)\,ds=\sigma^2\int_{\sigma^2/v}^{\infty}F_Z(u)\,u^{-2}\,du .
\]
The integral over $[z_0,\infty)$ lies in $[F_Z(z_0)/z_0,\,1/z_0]$, and on $[\sigma^2/v,z_0]$ the integrand is of order $u^{\alpha-2}L(u)$, whose integral is of order $(\sigma^2)^{\alpha-1}L(\sigma^2)$ if $\alpha<1$, of order $\log(1/\sigma^2)L$ if $\alpha=1$, and bounded if $\alpha>1$.
\end{proof}

\begin{proofof}{Proof of Theorem~\ref{thm:exponent}}
By Lemma~\ref{lem:sum}, $Y_T$ has lower-tail exponent $mT$. By Lemma~\ref{lem:product} with $\alpha=mT$, $Z=XY_T$ has lower-tail exponent $\min(\beta,mT)$, with a logarithmic factor when $\beta=mT$. Lemma~\ref{lem:capped} then yields~\eqref{eq:exponent}; the logarithmic factors arise exactly when the minimum is attained more than once. If $v$ is random with values in $[v_-,v_+]$, then $\min(v_-,\sigma^2/Z)\le\min(v,\sigma^2/Z)\le\min(v_+,\sigma^2/Z)$, and both bounds have the same order. In the linear-Gaussian case with $Z$ independent of $\varphi$, the Bayes risk equals $\E[(v^{-1}+Z/\sigma^2)^{-1}]$, which lies between $\tfrac12\Phi_T$ and $\Phi_T$.
\end{proofof}

\begin{proofof}{Proof of Corollary~\ref{cor:shift}}
The first statement follows from Theorem~\ref{thm:exponent}, since $\min(\beta,mT,1)=\beta$ for all $T\ge1$ when $\beta<\min(m,1)$. If $F_X$ is regularly varying at zero with index $\beta$ and $\E[Y_T^{-\beta-\epsilon}]<\infty$ for some $\epsilon>0$, Breiman's lemma \citep{breiman1965limit} gives $\PP(XY_T\le t)\sim\E[Y_T^{-\beta}]F_X(t)$. Substituting into the leading term of Lemma~\ref{lem:capped} shows that the ratio $\Phi_T/\Phi_1$ converges to $\E[Y_T^{-\beta}]/\E[S^{-\beta}]$, which is the stated shift in decibels after conversion. For $S\sim\mathrm{Exp}(1)$, $Y_T\sim\mathrm{Gamma}(T,1)$ and $\E[Y_T^{-\beta}]=\Gamma(T-\beta)/\Gamma(T)$, and the moment condition holds for $\beta<1$.
\end{proofof}

\paragraph{The erasure floor.}
This paragraph complements Theorem~\ref{thm:exponent} of Section~\ref{sec:risk}.
Theorem~\ref{thm:exponent} concerns parts that are reported. When all $T$ looks of a part are erased, the measurement carries no information about it, and the remaining uncertainty is set by the other parts. Let $A_k$ denote the event that part $k$ is erased in all looks, and let $\mathcal O_{-k}$ denote all other observations, including the erasure indicators.

\begin{proposition}[Erasure floor]\label{prop:erasure}
For any estimator $\hat\varphi$ of a coordinate $\varphi$ of part $k$,
\[
\E(\hat\varphi-\varphi)^2\;\ge\;\E\big[\mathbf 1\{A_k\}\,\Var(\varphi\mid \mathcal O_{-k},A_k)\big].
\]
If, in addition, a look of part $k$ is erased when its returned power falls below a threshold $\tau$, independently across looks given $\theta$, then $\PP(A_k\mid\theta)=q(\theta)^T$ with $q(\theta)=\PP(S\le\tau/G_k(\theta))$, which decreases with $T$ to $\mathbf 1\{G_k(\theta)=0\}$.
\end{proposition}

Proposition~\ref{prop:erasure} shows that the error on an erased part is governed by its conditional prior given the other parts, including the information carried by the erasure itself under (A3), and that diversity removes erasures caused by scintillation but not those caused by occlusion. Appendix~\ref{app:risk} describes a gated estimator that attains the floor up to a term of the order of~\eqref{eq:capped}. Thresholding fits the same picture: a threshold proportional to the strongest return adds a floor that does not decrease with $\sigma$, whereas a threshold $c\sigma^2$ is lossless for $c\le1/v$ (Proposition~\ref{prop:censor} below).

For Rayleigh scintillation, the shift of Corollary~\ref{cor:shift} is $d_T=\tfrac{10}{\beta}\log_{10}\big(\Gamma(1-\beta)\Gamma(T)/\Gamma(T-\beta)\big)$ decibels.

\paragraph{Erasure floor and achievability.}
\begin{proofof}{Proof of Proposition~\ref{prop:erasure}}
On $A_k$ the observation equals $(\mathcal O_{-k},A_k)$, so $\hat\varphi$ is a function of it and its conditional mean squared error is at least $\Var(\varphi\mid \mathcal O_{-k},A_k)$; taking expectations gives the lower bound. If looks are erased independently given $\theta$ with probability $q(\theta)=\PP(S\le\tau/G_k(\theta))$, then $\PP(A_k\mid\theta)=q(\theta)^T$, which decreases with $T$ to $\mathbf 1\{q(\theta)=1\}$, and $q(\theta)=1$ exactly when $G_k(\theta)=0$.
\end{proofof}

\noindent\textbf{Remark (achievability).} Let $\mathcal R$ denote the set of reported looks of part $k$, $J_{\mathcal R}$ their combined information, and $\bar v=\Var(\varphi\mid\mathcal O_{-k},\mathcal R)\le v_+$. Suppose that (U1) a local estimator $\tilde\varphi$ based on the reported looks satisfies $\E[(\tilde\varphi-\varphi)^2\mid\cdot]\le C_1\sigma^2/J_{\mathcal R}$ whenever $J_{\mathcal R}\ge c_0\sigma^2/v_-$, and that (U2) an estimate $\hat J$ of $J_{\mathcal R}$ satisfies $\PP(\hat J\notin[J_{\mathcal R}/2,2J_{\mathcal R}])\le\epsilon(J_{\mathcal R}/\sigma^2)$ for a decreasing function $\epsilon$. Consider the estimator that outputs the conditional mean $\bar m=\E[\varphi\mid\mathcal O_{-k},\mathcal R]$ when $\mathcal R=\emptyset$ or $\hat J<\lambda\sigma^2/v_-$, and otherwise outputs $\tilde\varphi$ truncated to the interval $[\bar m-c\sqrt{v_+},\bar m+c\sqrt{v_+}]$. On $A_k$ its conditional risk equals the floor. Off $A_k$, when the gate is correct it selects the conditional mean only if $J_{\mathcal R}\lesssim\sigma^2/v_-$, where $\bar v\le v_+\lesssim\sigma^2/J_{\mathcal R}$, and selects the truncated local estimate only if $J_{\mathcal R}\gtrsim\sigma^2/v_-$, where truncation does not increase the error by more than a constant factor; when the gate errs, the truncation bounds the conditional risk by a constant multiple of $v_+$. The risk is therefore at most the floor plus $C\,\E[\min(v_+,\sigma^2/J_{\mathcal R})\mathbf 1\{A_k^c\}]+C'v_+\,\E[\epsilon(J_{\mathcal R}/\sigma^2)]$.

\begin{proposition}[Cost of thresholding]\label{prop:censor}
Suppose that reports with $Z\le\tau$ are erased, so that the risk is $v$ on erased reports and $\min(v,\sigma^2/Z)$ otherwise, and let $F_Z(u)\sim c_Zu^{\alpha}$ with $\alpha<1$. (a) If $\tau$ does not depend on $\sigma$, then for $\sigma^2\le v\tau$ the risk equals $vF_Z(\tau)+\sigma^2\E[Z^{-1};Z>\tau]$, which contains the floor $vF_Z(\tau)$. (b) If $\tau=c\sigma^2$, the risk equals $\Phi(\sigma)$ whenever $c\le1/v$, and otherwise $\Phi^{c}(\sigma)/\Phi(\sigma)\to(1-\alpha)(vc)^{\alpha}+\alpha(vc)^{\alpha-1}\ge1$.
\end{proposition}

\begin{proof}
(a) Erased reports contribute $vF_Z(\tau)$, and on $\{Z>\tau\}$ we have $\sigma^2/Z<\sigma^2/\tau\le v$. (b) If $c\le1/v$, every erased report satisfies $\sigma^2/Z\ge v$, where the uncensored risk already equals $v$. If $c>1/v$, the risk equals $vF_Z(c\sigma^2)+\sigma^2\E[Z^{-1};Z>c\sigma^2]$; the first term is $c_Zvc^{\alpha}\sigma^{2\alpha}(1+o(1))$, and integration by parts gives $\sigma^2\E[Z^{-1};Z>c\sigma^2]=c_Z\alpha c^{\alpha-1}\sigma^{2\alpha}/(1-\alpha)\,(1+o(1))$. Dividing by $\Phi(\sigma)\sim c_Zv^{1-\alpha}\sigma^{2\alpha}/(1-\alpha)$ gives the ratio, whose derivative in $x=vc$ is $\alpha(1-\alpha)x^{\alpha-2}(x-1)\ge0$.
\end{proof}

% ==================================================================
\section{Proofs for Section~\ref{sec:decomp}}\label{app:decomp}
% ==================================================================

\begin{proofof}{Proof of Theorem~\ref{thm:decomp}}
By (A1), $p(y\mid\theta,M,J)=p(y\mid\theta_\Vis,M,J)$, hence $p(\theta_\Era\mid y,\theta_\Vis,M,J)=p(\theta_\Era\mid\theta_\Vis,M,J)$ under any prior, and the latter is proportional to $\pi(\theta_\Era\mid\theta_\Vis)\PP(M,J\mid\theta)$. The tower property gives $f^{\pi}_\Era=\E_\pi[\theta_\Era\mid \mathcal I]=\E_\pi\big[\E_\pi[\theta_\Era\mid\theta_\Vis,M,J]\,\big|\,\mathcal I\big]=\E_\pi[g^{M,J}_\pi(\theta_\Vis)\mid \mathcal I]$, and~\eqref{eq:decomp} follows by adding and subtracting $\E_{\tgt}[g^{M,J}_{\src}(\theta_\Vis)\mid \mathcal I]$. For any unit vector $e$, the function $e^\top g^{M,J}_{\src}$ is $\Lip(g^{M,J}_{\src})$-Lipschitz, so Kantorovich--Rubinstein duality gives $|e^\top(\E_{\src}-\E_{\tgt})[g^{M,J}_{\src}\mid \mathcal I]|\le\Lip(g^{M,J}_{\src})\,W_1$; taking the supremum over $e$ yields the inequality.
\end{proofof}

\paragraph{Immunity of precisely measured parts.}
Let $p$ and $p'$ denote the source and target posteriors of $\theta_\Vis$ given $\mathcal I$. Both are proportional to the same likelihood multiplied by the respective prior, so $dp/dp'=w/\E_{p'}[w]$ with $w=\src(\theta_\Vis\mid M,J)/\tgt(\theta_\Vis\mid M,J)$. If both posteriors are supported on a set of diameter $D_\Vis$ on which $\log w$ varies by at most $\omega_\Vis$, as is the case for priors with bounded support, then $dp/dp'\ge e^{-\omega_\Vis}$, so $\TV(p,p')\le1-e^{-\omega_\Vis}$, and $W_1(p,p')\le D_\Vis\TV(p,p')$. For posteriors with unbounded support, the same bound holds up to the posterior mass outside such a set. Under hard self-masking, $g^{M,J}_{\src}$ can be discontinuous at the boundary of the erasure region, so that its Lipschitz constant is infinite; the following bound, which uses no Lipschitz constant, applies in that case. Applying the argument to the erased part directly, with $D$ the diameter of the set of erased-part values compatible with $\mathcal I$, gives $\|f^{\src}_\Era-f^{\tgt}_\Era\|\le D(1-e^{-\omega})$. This order is attained: for two poses with the same likelihood and erased-part values $\pm D/2$, a target prior with equal weights and a source prior with weights proportional to $e^{\pm\omega/2}$ give $f^{\tgt}_\Era=0$ and $f^{\src}_\Era=(D/2)\tanh(\omega/2)$.

\begin{proofof}{Proof of Corollary~\ref{cor:gauss}}
In the linear-Gaussian submodel, $g^{M,J}_\pi(\theta_\Vis)=\mu_\Era+\Kg(\theta_\Vis-\mu_\Vis)$ is affine, and Theorem~\ref{thm:decomp} gives $f^{\pi}_\Era=\mu_\Era+\Kg(f^{\pi}_\Vis-\mu_\Vis)$ for any Gaussian prior with covariance $\Sigma$. Applying this to $\tgt$ and subtracting it from $f_\Era=\mu_\Era+\Kg(f_\Vis-\mu_\Vis)+r$ gives $f_\Era-f^{\tgt}_\Era=\Kg(f_\Vis-f^{\tgt}_\Vis)-(\delta_\Era-\Kg\delta_\Vis)+r$, which is~\eqref{eq:identity}. For the source Bayes estimator, $f^{\pi}_\Vis=\mu_\Vis+\Wv(y-\mu_\Vis)$, so $f^{\src}_\Vis-f^{\tgt}_\Vis=(I-\Wv)(\mu_\Vis-\mu'_\Vis)=-(I-\Wv)\delta_\Vis$. The expressions for $\mathcal R_\Vis$ and $\mathcal R_\Era$ follow from~\eqref{eq:regret}, since these deviations are deterministic.
\end{proofof}

% ==================================================================
\section{Proofs for Section~\ref{sec:minimax}}\label{app:minimax}
% ==================================================================

\begin{proofof}{Proof of Theorem~\ref{thm:minimax}}
\emph{Translation structure.} By Corollary~\ref{cor:gauss}, under $\mu'_t=\mu+t(u,\Kg u)$ the target Bayes estimator satisfies $f^{t}_\Vis=\mu_\Vis+tu+\Wv(y-\mu_\Vis-tu)=f^{0}_\Vis+tw$ and $f^{t}_\Era=\mu_\Era+t\Kg u+\Kg(f^{t}_\Vis-\mu_\Vis-tu)=f^{0}_\Era+t\Kg w$.

\emph{Lower bound.} Let $\bar t=\min\big(\rho,\,1/(2\sqrt{(N+1)\lambda_u})\big)$ and $g=f_\Era-f^{0}_\Era$. For any vectors, $\|g-a\|^2+\|g+a\|^2\ge2\|a\|^2$; with $a=\bar t\Kg w$ this gives
\[
\max_{\pm}\mathcal R_\Era\ge\tfrac12\big(\mathcal R_\Era(+\bar t)+\mathcal R_\Era(-\bar t)\big)\ge\bar t^{\,2}\|\Kg w\|^2\big(1-\TV(P_+^{\otimes(N+1)},P_-^{\otimes(N+1)})\big),
\]
where $P_\pm=\mathcal N(\mu_\Vis\pm\bar tu,\Gv)$. Since $\KL(P_+^{\otimes(N+1)}\|P_-^{\otimes(N+1)})=2(N+1)\bar t^{\,2}\lambda_u\le\tfrac12$, Pinsker's inequality gives $\TV\le\tfrac12$, and $\bar t^{\,2}\ge\tfrac14\min(\rho^2,1/((N+1)\lambda_u))$.

\emph{Upper bound.} Let $\bar y$ be the mean of the $N+1$ observations, $\hat t=\mathrm{clip}_{[-\rho,\rho]}\big(u^\top\Gv^{-1}(\bar y-\mu_\Vis)/\lambda_u\big)$, and $f=f^{\hat t}$. Then $f_\Era-f^{t}_\Era=(\hat t-t)\Kg w$. The unclipped estimate is unbiased with variance $1/((N+1)\lambda_u)$, clipping to $[-\rho,\rho]\ni t$ does not increase $|\hat t-t|$, and $|\hat t-t|\le2\rho$. The visible-part statements follow by replacing $\Kg w$ with $w$.

\emph{Ratio of the minimax regrets.} Let $\mathfrak M=\inf_{\hat t}\sup_{|t|\le\rho}\E_t(\hat t-t)^2$ be the minimax risk of estimating $t$ from the $N+1$ observations. For any estimator $f$, the scalar $\hat t=\langle f_\Era-f^{0}_\Era,\Kg w\rangle/\|\Kg w\|^2$ satisfies $\|f_\Era-f^{t}_\Era\|^2=\|f_\Era-f^{0}_\Era-t\Kg w\|^2\ge\|\Kg w\|^2(\hat t-t)^2$, by projection onto the direction of $\Kg w$; conversely, every scalar estimator $\hat t$ yields the estimator $f^{\hat t}$ with $\|f^{\hat t}_\Era-f^{t}_\Era\|^2=\|\Kg w\|^2(\hat t-t)^2$. The minimax erased-part regret therefore equals $\|\Kg w\|^2\mathfrak M$, and by the same argument the minimax visible-part regret equals $\|w\|^2\mathfrak M$, so their ratio is $\kappa(u)$.
\end{proofof}

\paragraph{Heterogeneous information.}
\begin{proofof}{Proof of Theorem~\ref{thm:hetero}}
\emph{Translation structure.} Conditionally on $\xi$, the computation in the proof of Theorem~\ref{thm:minimax} with a general direction $u$ gives $f^{t}_\Vis=\mu_\Vis+tu_\Vis+W(\xi)(y-\mu_\Vis-tu_\Vis)=f^{0}_\Vis+t\,w(\xi)$ and $f^{t}_\Era=\mu_\Era+tu_\Era+K(\xi)(f^{t}_\Vis-\mu_\Vis-tu_\Vis)=f^{0}_\Era+t\,c(\xi)$, with $w(\xi)$ and $c(\xi)$ as in~\eqref{eq:sens}.

\emph{Lower bound.} Let $\bar t=\min\big(\rho,\,1/(2\sqrt{\lambda_\infty+N\bar\lambda})\big)$, let $\xi_0$ denote the pattern and information of the test observation, and let $Z$ denote the remaining data, namely the test measurement $y_0$ and the pairs $(\xi_i,y_i)_{i\le N}$. For any estimator $f$, write $g=f_\Era-f^{0}_\Era$, a function of $(\xi_0,Z)$. The law of $\xi_0$ does not depend on $t$, and conditionally on $\xi_0$ the pointwise inequality $\|g-a\|^2+\|g+a\|^2\ge2\|a\|^2$ with $a=\bar t\,c(\xi_0)$ gives
\[
\max_{\pm}\mathcal R_\Era(\pm\bar t)\;\ge\;\bar t^{\,2}\,\E\Big[\|c(\xi_0)\|^2\big(1-\TV(P^{\xi_0}_{+},P^{\xi_0}_{-})\big)\Big],
\]
where $P^{\xi_0}_{\pm}$ is the conditional law of $Z$ given $\xi_0$ under the shift $\pm\bar t$. Under both hypotheses the $\xi_i$ are i.i.d.\ with the same law, and given them the measurements are independent Gaussians with covariances $\Gamma(\xi_i)$ and means that differ by $2\bar tu_{\Vis(\xi_i)}$. By the chain rule for the Kullback--Leibler divergence,
\[
\KL\big(P^{\xi_0}_{+}\,\|\,P^{\xi_0}_{-}\big)=2\bar t^{\,2}\Big(\lambda(\xi_0)+\sum_{i=1}^N\E\lambda(\xi_i)\Big)=2\bar t^{\,2}\big(\lambda(\xi_0)+N\bar\lambda\big)\le2\bar t^{\,2}\big(\lambda_\infty+N\bar\lambda\big)\le\tfrac12 ,
\]
so that Pinsker's inequality gives $\TV\le\tfrac12$ for every $\xi_0$. Hence $\max_\pm\mathcal R_\Era\ge\tfrac12\bar t^{\,2}A_\Era$, and $\bar t^{\,2}\ge\tfrac14\min\big(\rho^2,1/(\lambda_\infty+N\bar\lambda)\big)$.

\emph{Upper bound.} For $N=0$, the choice $\hat t=0$ gives $\mathcal R_\Era=t^2A_\Era\le\rho^2A_\Era$. For $N\ge1$, let $g_i=u_{\Vis(\xi_i)}^\top\Gamma(\xi_i)^{-1}(y_i-\mu_{\Vis(\xi_i)})$ and $\lambda_i=\lambda(\xi_i)$, so that, given $\xi_1,\dots,\xi_N$, the $g_i$ are independent with $g_i\sim\mathcal N(t\lambda_i,\lambda_i)$. Let $\Lambda=\sum_i\lambda_i$, $\hat t=\mathrm{clip}_{[-\rho,\rho]}\big(\sum_ig_i/\Lambda\big)$, and $f=f^{\hat t}$. Then $f_\Era-f^{t}_\Era=(\hat t-t)\,c(\xi_0)$, and since $\hat t$ is independent of the test observation, $\mathcal R_\Era(f)=A_\Era\,\E(\hat t-t)^2$. The unclipped estimate is conditionally unbiased with variance $1/\Lambda$, and clipping to an interval that contains $t$ does not increase $|\hat t-t|\le2\rho$, so $\E[(\hat t-t)^2\mid\xi_{1:N}]\le\min(4\rho^2,1/\Lambda)$. Since $\lambda\le\lambda_\infty$, the reverse Markov inequality $\bar\lambda\le\bar\lambda/2+\lambda_\infty\PP(\lambda\ge\bar\lambda/2)$ gives $\PP(\lambda\ge\bar\lambda/2)\ge p_*$. Let $B$ be the number of $i$ with $\lambda_i\ge\bar\lambda/2$. On the event $B\ge Np_*/2$, $\Lambda\ge Np_*\bar\lambda/4$, and by the Chernoff bound $\PP(B<Np_*/2)\le e^{-Np_*/8}$. Therefore $\E\min(4\rho^2,1/\Lambda)\le4\rho^2e^{-Np_*/8}+4/(Np_*\bar\lambda)$. Both estimators are admissible upper bounds on the minimax regret, which gives the minimum in the statement. The visible-part statements follow by replacing $c(\xi)$ with $w(\xi)$ throughout.
\end{proofof}

For a degenerate distribution of $\xi$, $\lambda_\infty=\bar\lambda=\lambda_u$ and $p_*=\tfrac12$, which recovers Theorem~\ref{thm:minimax} up to constants. For fixed information and random patterns, the shift may change the conditional structure ($u_\Era\ne K(\xi)u_\Vis$), and the corresponding component is learned together with $t$ because the shift family is parametric; Proposition~\ref{prop:selfmask} shows that this is no longer possible for nonparametric conditional shifts under self-masking.

\begin{proofof}{Proof of Corollary~\ref{cor:joint}}
For a fixed pattern, $\Gamma(\xi)=\Sigma_{\Vis\Vis}+\Nv(J)$ increases in the Loewner order with $\sigma$, so $\lambda(\xi)$ decreases with $\sigma$ for every $J$, and $\lambda(\xi)\le\lambda_0:=u_\Vis^\top\Sigma_{\Vis\Vis}^{-1}u_\Vis$. Fix $\sigma_0>0$. For $\sigma\le\sigma_0$, $\bar\lambda(\sigma)\ge\bar\lambda(\sigma_0)>0$ and $\lambda_\infty\le\lambda_0$, so that $p_*\ge p_0:=\bar\lambda(\sigma_0)/(2\lambda_0)$. For the lower bound, $\lambda_\infty+N\bar\lambda\le(N+1)\lambda_0\le2N\lambda_0$ for $N\ge1$, so that the minimum in Theorem~\ref{thm:hetero} is at least $1/(2N\lambda_0)$ once $N\ge1/(2\rho^2\lambda_0)$. For the upper bound, $4\rho^2e^{-Np_0/8}\le4/(Np_0\bar\lambda(\sigma_0))$ for all $N$ larger than a constant $N_1$ that depends only on $\rho$, $p_0$, and $\bar\lambda(\sigma_0)$, so that the minimum is at most $8/(Np_0\bar\lambda(\sigma_0))$. Finally, $u_\Era=\Kg u_\Vis$ gives $c(\xi)=\Kg(I-\Wv)u_\Vis$, so that $A_\Era=\E\|\Kg(I-\Wv)u_\Vis\|^2$, which by Proposition~\ref{prop:erasedexp}, applied with $u$ in place of $\delta$, lies between two constant multiples of $(\sigma^2)^{\beta_J}$ for $\sigma$ below some $\sigma_1$. The corollary follows with $\sigma_0$ replaced by $\min(\sigma_0,\sigma_1)$ and $N_0=\max(1,1/(2\rho^2\lambda_0),N_1)$. When $u_\Era\ne K(\xi)u_\Vis$, the same proposition gives $\E\|K(\xi)w(\xi)\|^2\to0$, and the Cauchy--Schwarz inequality gives $A_\Era\to\E\|u_\Era-K(\xi)u_\Vis\|^2$.
\end{proofof}

\paragraph{Beyond the linear-Gaussian model.} This paragraph states the extension summarized at the end of Section~\ref{sec:joint}. The product structure does not rest on Gaussian priors or on the exact translation structure; it is a local property of regular parametric shift families. Let $\{\tgt_s\}$ be a one-parameter family of target priors known to the learner, let $p_s$ be the law of one observation $Z=(M,J,y)$ under $\tgt_s$ for an arbitrary mechanism $\PP(M,J\mid\theta)$ that satisfies (A1) and may depend on the pose, and let $\dot f^{\,s}_\Era=\partial_sf^{\,s}_\Era$ denote the sensitivity of the target Bayes estimator to the shift parameter.

\begin{proposition}[Local asymptotic regret]\label{prop:lan}
Under the regularity conditions stated below, which include differentiability in quadratic mean of $\{p_s\}$ at $t$ with Fisher information $0<I(t)<\infty$,
\[
\lim_{c\to\infty}\ \liminf_{N\to\infty}\ N\,\inf_f\ \sup_{|s-t|\le c/\sqrt N}\ \mathcal R_\Era(f;s)\;\ge\;\frac{\E_t\|\dot f^{\,t}_\Era(Z)\|^2}{I(t)},
\]
and the bound is attained by the plug-in estimator $f^{\hat t}$ for any estimator $\hat t$ of the shift, computed from the unlabelled observations, that is efficient uniformly over this neighbourhood.
\end{proposition}

In the linear-Gaussian submodel with $\xi$ independent of the pose, $\dot f^{\,s}_\Era=c(\xi)$ and $I(t)=\bar\lambda$, so that Proposition~\ref{prop:lan} identifies the constant in Theorem~\ref{thm:hetero} as $A_\Era/(N\bar\lambda)$. In general, the propagation factor is the mean squared sensitivity of the target Bayes estimator to the shift, and the estimation factor is the inverse Fisher information of one observation. When the pattern and the information depend on the pose, this Fisher information includes what the pattern and the received energy themselves reveal about the shift, which an efficient estimator exploits by modelling the mechanism. An estimator that instead treats the information as an exogenous precision weight is no longer consistent, because weighting by $J$ favours poses that are measured well, a selection effect analogous to that of self-masking but without erasure; Section~\ref{sec:exp-adaptation} illustrates both effects. The proposition does not determine how the propagation factor scales with $\sigma$ outside the Gaussian model, which Section~\ref{sec:experiments} examines empirically.

\paragraph{Local asymptotic regret.}
We state the conditions of Proposition~\ref{prop:lan}. Write $\psi(s,z)=f^{\,s}_\Era(z)$, $\dot\psi=\partial_s\psi$, and $\dot\ell_s$ for the score of $p_s$, and fix $\varepsilon>0$.
(a) For every $z$, $s\mapsto p_s(z)$ is absolutely continuous; $\{p_s\}$ is differentiable in quadratic mean at $t$ with Fisher information $0<I(t)<\infty$, and $I(s)$ is continuous at $t$.
(b) $s\mapsto\psi(s,z)$ is twice continuously differentiable on $|s-t|\le2\varepsilon$, and $D(z)=\sup_{|u-t|\le2\varepsilon}\|\partial_u^2\psi(u,z)\|$ satisfies $\sup_{|s-t|\le\varepsilon}\E_sD(Z)^2<\infty$.
(c) The maps $s\mapsto\E_s[\dot\psi(t,Z)^\top\dot\psi(s,Z)]$ and $s\mapsto\E_s\|\dot\psi(t,Z)\|^2$ are continuous at $t$, and $\sup_{|s-t|\le\varepsilon}\E_s\big[\|\dot\psi(t,Z)\|^2\dot\ell_s(Z)^2\big]<\infty$.
For the upper bound, $\hat t$ takes values in $[t-\varepsilon,t+\varepsilon]$, depends only on the unlabelled observations, and satisfies $\sup_{|s-t|\le c/\sqrt N}\big|N\E_s(\hat t-s)^2-1/I(t)\big|\to0$ and $\sup_{|s-t|\le c/\sqrt N}N^2\E_s(\hat t-s)^4<\infty$ for every $c$; under classical conditions a truncated maximum-likelihood estimator has these properties.

\begin{proofof}{Proof of Proposition~\ref{prop:lan}}
\emph{Lower bound.} Let $\lambda_1$ be a continuously differentiable density on $[-1,1]$ that vanishes at $\pm1$ and has finite Fisher information $J(\lambda_1)$, and let $\lambda_N(s)=(\sqrt N/c)\lambda_1(\sqrt N(s-t)/c)$, so that $J(\lambda_N)=NJ(\lambda_1)/c^2$. Write $X=(Z_0,Z_1,\dots,Z_N)$ for the test and unlabelled observations, $T(X)$ for an estimator of $\psi(s,Z_0)$, and $S=\lambda_N'(s)/\lambda_N(s)+\sum_{i=0}^N\dot\ell_s(Z_i)$ for the score of the joint density $\lambda_N(s)\prod_ip_s(Z_i)$. For any function $h$ of $z_0$ alone, integration by parts in $s$, as in the proof of the van Trees inequality \citep{gill1995vantrees}, whose boundary terms vanish because $\lambda_N$ vanishes at the endpoints and neither $T$ nor $h$ depends on $s$, gives
\[
\E\big[(T-\psi(s,Z_0))^\top h(Z_0)\,S\big]=\E\big[\dot\psi(s,Z_0)^\top h(Z_0)\big],
\]
where the expectation is over $s\sim\lambda_N$ and $X\sim p_s^{\otimes(N+1)}$. By the Cauchy--Schwarz inequality,
\[
\E\|T-\psi(s,Z_0)\|^2\;\ge\;\frac{\big(\E[\dot\psi(s,Z_0)^\top h(Z_0)]\big)^2}{\E\big[\|h(Z_0)\|^2S^2\big]} .
\]
We take $h=\dot\psi(t,\cdot)$. Applying the scalar van Trees inequality to each coordinate of $\psi$ would instead give the weaker numerator $\|\E\dot\psi\|^2$, since $\dot\psi$ depends on the test observation. Given $s$, the unlabelled scores are independent of $Z_0$ and have mean zero, so the cross terms between them and the remaining terms vanish, and
\[
\E\big[\|h(Z_0)\|^2S^2\big]\le N\sup_{|s-t|\le c/\sqrt N}\E_s\|h(Z)\|^2I(s)+2J(\lambda_N)\sup_{|s-t|\le c/\sqrt N}\E_s\|h(Z)\|^2+2\sup_{|s-t|\le c/\sqrt N}\E_s\big[\|h(Z)\|^2\dot\ell_s(Z)^2\big].
\]
By (a) and (c), as $N\to\infty$ the numerator converges to $A(t)^2$ with $A(t)=\E_t\|\dot\psi(t,Z)\|^2$, and the right-hand side equals $N\big(A(t)I(t)+2A(t)J(\lambda_1)/c^2+o(1)\big)$. Since the maximal risk over the support of $\lambda_N$ is at least the Bayes risk under $\lambda_N$,
\[
\liminf_{N\to\infty}N\inf_f\sup_{|s-t|\le c/\sqrt N}\mathcal R_\Era(f;s)\;\ge\;\frac{A(t)}{I(t)+2J(\lambda_1)/c^2},
\]
which converges to $A(t)/I(t)$ as $c\to\infty$.

\emph{Upper bound.} For $|s-t|\le c/\sqrt N$ and $N$ large, $s$ and $\hat t$ lie in $[t-2\varepsilon,t+2\varepsilon]$, and Taylor's theorem gives $f^{\hat t}_\Era(Z_0)-f^{\,s}_\Era(Z_0)=(\hat t-s)\dot\psi(s,Z_0)+r$ with $\|r\|\le\tfrac12(\hat t-s)^2D(Z_0)$. Because $\hat t$ is independent of $Z_0$,
\[
\mathcal R_\Era(f^{\hat t};s)=\E_s(\hat t-s)^2\,\E_s\|\dot\psi(s,Z)\|^2+O\big(\E_s|\hat t-s|^3+\E_s(\hat t-s)^4\big)=\frac{A(s)}{NI(t)}+o(N^{-1})
\]
uniformly over the neighbourhood, by the moment conditions on $\hat t$ and (b). Continuity of $A$ at $t$, which follows from (b) and (c) because $\|\dot\psi(s,z)-\dot\psi(t,z)\|\le|s-t|D(z)$, completes the proof.
\end{proofof}

\paragraph{Numerical check.}
We evaluated the bounds of Theorem~\ref{thm:hetero} with $\Sigma$ the covariance of the M4Human training poses (with $0.25\,\mathrm{cm}^2$ added to the diagonal), $u$ the normalized difference between the mean poses of the two orientation domains, and $J_k=U_k^{1/\beta}$ with $U_k$ uniform, independent across parts and observations, for $\beta\in\{0.4,1.5\}$. We considered a fixed pattern in which the left elbow and wrist are erased and $u_\Era=\Kg u_\Vis$, and random patterns in which each limb joint is erased independently with probability $0.06$ and $u$ is left unchanged, so that the shift alters the conditional structure. For eleven noise levels between $0.004$ and $4$\,cm and $N\in\{0,4,16,64,256,1024\}$, the worst-case regret of the truncated weighted least-squares estimator over $t\in\{0,\pm\rho/2,\pm\rho\}$ ($\rho=20$, 3{,}000 draws of $\xi$ per noise level) lies between the two bounds in all 264 configurations, and for $N\ge64$ it equals $A_\Era/(N\bar\lambda)$ to within a factor between 0.97 and 1.09. Over the whole range of noise levels, $\bar\lambda$ varies by less than 20\% and remains within 20\% of $\lambda_\infty$, so that the dependence on $\sigma$ is carried by the propagation factor. For the fixed pattern, the local slopes of $\log A_\Era$ in $\log\sigma^2$ over the three smallest noise intervals are 0.43 to 0.46 for $\beta=0.4$, and between 1.52 and 1.64 for $\beta=1.5$ over $\sigma\in[0.016,1]$\,cm (1.75 and 1.92 over the two smallest intervals, where $A_\Era$ is dominated by rare draws of low information), compared with the predictions 0.4 and 1.5; the increase of the signal-to-noise ratio required to halve $A_\Era$ is 6.6 to 6.9\,dB for $\beta=0.4$ and 1.6 to 2.0\,dB for $\beta=1.5$ at $\sigma\le0.06$\,cm, compared with 7.5 and 2.0\,dB. The larger slopes at the smallest noise levels for $\beta=1.5$ arise because 3{,}000 draws contain almost no information values below $\sigma^2/v$, which dominate $A_\Era$ when $1<\beta_J<2$: recomputing $A_\Era$ for the fixed pattern from $4\times10^5$ draws and $\sigma$ down to 0.002\,cm gives local slopes of 0.41 and 0.43 over the two smallest intervals for $\beta=0.4$ and between 1.53 and 1.62 for $\sigma\in[0.004,1]$\,cm for $\beta=1.5$, with exchange rates of 7.3 and 1.9 to 2.0\,dB, and the slope 1.76 remains only in the smallest interval, where the expected number of such draws is again below one. For random patterns, $A_\Era$ converges to the positive conditional-shift component as $\sigma\to0$, while its propagated part decreases with local slopes, for $\sigma\le0.06$\,cm, between 0.44 and 0.59 for $\beta=0.4$ and between 1.33 and 1.88 for $\beta=1.5$.

\paragraph{Adaptation from a compressed representation.}
The upper bound of Theorem~\ref{thm:minimax} uses the raw observation, which carries the information about the shift. A learned estimator often exposes only a representation that has already been shrunk towards the source prior, and such a representation can discard this information.

\begin{corollary}[Adaptation from a compressed representation]\label{cor:repr}
Suppose that the learner observes the $N$ unlabelled target observations only through representations $h_i=\mu_\Vis+B(y_i-\mu_\Vis)+\zeta_i$, with $\zeta_i\sim\mathcal N(0,H)$ independent and $H\succ0$, while the test observation is available in raw form. Then the bounds of Theorem~\ref{thm:minimax} hold with $(N+1)\lambda_u$ replaced by $N\lambda^{h}_u+\lambda_u$, where $\lambda^{h}_u=(Bu)^\top(B\Gv B^\top+H)^{-1}Bu\le\lambda_u$. In particular, for fixed $N$, the reduction of the regret due to the unlabelled observations vanishes as $Bu\to0$ with $H$ fixed, whereas for $H=0$ and invertible $B$ no information is lost.
\end{corollary}

A representation that shrinks optimally along the directions in which the source prior is concentrated therefore retains little information about shifts along those directions, which suggests applying adaptation before the shrinkage rather than after it.

\begin{proofof}{Proof of Corollary~\ref{cor:repr}}
Under the shift $t$, the representations $h_1,\dots,h_N$ are i.i.d.\ $\mathcal N(\mu_\Vis+tBu,\,B\Gv B^\top+H)$ and independent of the raw test observation $y\sim\mathcal N(\mu_\Vis+tu,\Gv)$, and the target Bayes estimator is still the translation of $f^{0}$ by $t\Kg w$. The Kullback--Leibler divergence between the hypotheses $\pm\bar t$ is therefore $2\bar t^2(N\lambda^h_u+\lambda_u)$, and the generalized least-squares estimate that combines the $h_i$ with $y$ has variance $1/(N\lambda^h_u+\lambda_u)$, so the two-point argument and the upper bound apply with this quantity. For the comparison $\lambda^h_u\le\lambda_u$, note that $Bu$ lies in the range of $B\Gv B^\top$, that $(B\Gv B^\top+H)^{-1}\preceq(B\Gv B^\top)^{+}$ on this range, and that $(Bu)^\top(B\Gv B^\top)^{+}Bu=\|P\,\Gv^{-1/2}u\|^2\le u^\top\Gv^{-1}u$, where $P$ is the orthogonal projection onto the row space of $B\Gv^{1/2}$. If $H=0$ and $B$ is invertible, the last two quantities are equal.
\end{proofof}

% ==================================================================
\section{Proofs for Section~\ref{sec:exponents}}\label{app:exponents}
% ==================================================================

The analysis of Section~\ref{sec:exponents} rests on the following generalization of the asymptotics of the capped functional.

\begin{lemma}\label{lem:moments}
Let $J\ge0$ satisfy $\PP(J\le x)\asymp x^{\beta_J}$ as $x\to0$. Then, for $p>0$, as $\sigma\to 0$,
\[
\E\Big[\Big(\frac{\sigma^2}{\sigma^2+vJ}\Big)^{p}\Big]\;\asymp\;(\sigma^2)^{\min(\beta_J,\,p)},
\]
with an additional factor $\log(1/\sigma^2)$ when $\beta_J=p$.
\end{lemma}

The case $p=1$ recovers the capped functional, since $v\sigma^2/(\sigma^2+vJ)$ is within a factor of two of $\min(v,\sigma^2/J)$, whereas $p=2$ describes the squared shrinkage complement that enters the regret.

For erased parts, the regret of the source Bayes estimator is $\|\Kg(I-\Wv)\delta_\Vis+\eta\|^2$ by Corollary~\ref{cor:gauss}; the conditional shift $\eta$ does not depend on the noise level, while the propagated term inherits the exponent of the visible shrinkage bias.

\begin{proposition}[Propagated bias on erased parts]\label{prop:erasedexp}
In the correlated setting of Appendix~\ref{app:exponents}, applied to the visible block with an erased block $\Era$, suppose that the conditional gain has a column block $(\Kg)_{\cdot k}$ of full column rank for a visible part $k$ with $(\Sigma_{\Vis\Vis}^{-1}\delta_\Vis)_k\ne0$. Then $\E\|\Kg(I-\Wv)\delta_\Vis\|^2\le C(\sigma^2)^{\min(\beta_J,2)}$ for all $\beta_J$, with a matching lower bound of order $(\sigma^2)^{\beta_J}$ when $\beta_J<2$. Consequently, the erased-part regret of the source Bayes estimator converges to $\|\eta\|^2$ as $\sigma\to0$, at the rate of the propagated term when $\eta=0$.
\end{proposition}

\begin{proofof}{Proof of Lemma~\ref{lem:moments}}
Let $s=\sigma^2/v$. On $\{J\le s\}$ the integrand lies in $[2^{-p},1]$, so this event contributes a term of order $\PP(J\le s)\asymp s^{\beta_J}$. On $\{J>s\}$ the integrand is within constant factors of $(s/J)^p$, so this event contributes a term of order $s^p\int_s^\infty x^{-p}\,dF_J(x)$. Integration by parts gives $\int_s^1x^{-p}\,dF_J(x)\asymp\int_s^1x^{\beta_J-p-1}\,dx$, which is of order $s^{\beta_J-p}$, $\log(1/s)$, or $1$ according as $\beta_J<p$, $\beta_J=p$, or $\beta_J>p$, and the integral over $(1,\infty)$ is at most $\PP(J>1)$.
\end{proofof}

\begin{proofof}{Proof of Theorem~\ref{thm:exponents}, independent coordinates}
Coordinatewise, the posterior variance is $v\sigma^2/(\sigma^2+vJ)$ and the shrinkage complement is $\sigma^2/(\sigma^2+vJ)$, so the Bayes risk is $v\,\E[\sigma^2/(\sigma^2+vJ)]$ per coordinate and the regret of the source Bayes estimator is $\delta_j^2\,\E[(\sigma^2/(\sigma^2+vJ))^2]$ for coordinate $j$. Lemma~\ref{lem:moments} with $p=1$ and $p=2$ gives the two exponents.
\end{proofof}

\paragraph{Correlated priors.}
Let $\theta\in\R^{3K}$ have prior $\mathcal N(\mu,\Sigma)$ with $v_-I\preceq\Sigma\preceq v_+I$, let the information $J_k$ of each part be i.i.d.\ and independent of $\theta$ with lower-tail exponent $\beta_J$, and let $P=\mathrm{blockdiag}(J_k\sigma^{-2}I_3)$ and $Q=\Sigma^{-1}+P$. Write $\varphi_p(\sigma;v)=\E[(\sigma^2/(\sigma^2+vJ))^p]$, $J_{\min}=\min_kJ_k$, $\tilde v_k=1/\lambda_{\max}((\Sigma^{-1})_{kk})$ for the smallest conditional variance of part $k$ given all other parts, and $b=\Sigma^{-1}\delta$.

\begin{theorem}[Exponents for correlated priors]\label{thm:corr}
The Bayes risk $R^\star(\sigma)=\E\tr Q^{-1}$ and the regret $\mathcal R(\sigma)=\E\|(I-W)\delta\|^2$ of the source Bayes estimator satisfy
\[
3\sum_k\tilde v_k\,\varphi_1(\sigma;\tilde v_k)\;\le\;R^\star(\sigma)\;\le\;3K\,v_+\,\E\Big[\frac{\sigma^2}{\sigma^2+v_+J_{\min}}\Big],
\]
\[
\frac18\sum_k\tilde v_k^2\|b_k\|^2\varphi_2(\sigma;\tilde v_k)\;\le\;\mathcal R(\sigma)\;\le\;v_+^2\|b\|^2\,\E\Big[\Big(\frac{\sigma^2}{\sigma^2+v_+J_{\min}}\Big)^2\Big],
\]
where the lower bound on $\mathcal R$ holds for $\sigma$ smaller than a constant depending on $\Sigma$, $\delta$, and the law of $J$. Hence $R^\star\asymp(\sigma^2)^{\min(\beta_J,1)}$ and, for $\delta\ne0$, $\mathcal R\asymp(\sigma^2)^{\min(\beta_J,2)}$.
\end{theorem}

\begin{proof}
\emph{Identity.} $(I-W)\delta=P^{-1}(\Sigma+P^{-1})^{-1}\delta=(\Sigma P+I)^{-1}\delta=Q^{-1}\Sigma^{-1}\delta=Q^{-1}b$.

\emph{Upper bounds.} Since $\lambda_{\min}(Q)\ge1/v_++J_{\min}/\sigma^2$, we have $\tr Q^{-1}\le3K/(1/v_++J_{\min}/\sigma^2)$ and $\|Q^{-1}b\|\le\|b\|/(1/v_++J_{\min}/\sigma^2)$; taking expectations gives the upper bounds.

\emph{Lower bound on $R^\star$.} For a positive definite $Q$, the diagonal block $(Q^{-1})_{kk}$ dominates $(Q_{kk})^{-1}$, so $\tr Q^{-1}\ge\sum_k\tr\big((\Sigma^{-1})_{kk}+J_k\sigma^{-2}I\big)^{-1}\ge\sum_k3\tilde v_k\sigma^2/(\sigma^2+\tilde v_kJ_k)$.

\emph{Lower bound on $\mathcal R$.} Fix $\epsilon>0$ with $K\,\PP(J<\epsilon)\le\tfrac12$ and let $B_k=\{J_j\ge\epsilon\ \forall j\ne k\}$, which is independent of $J_k$ and has probability at least $\tfrac12$. On $B_k$, $Q_{-k}\succeq(\epsilon/\sigma^2)I$, and the Schur complement gives $x_k:=(Q^{-1}b)_k=N_k^{-1}\big(b_k-Q_{k,-k}Q_{-k}^{-1}b_{-k}\big)$ with $N_k\preceq Q_{kk}$ and $Q_{k,-k}=(\Sigma^{-1})_{k,-k}$. For $\sigma^2\le\epsilon\|b_k\|/(2\|\Sigma^{-1}\|\|b\|)$ the vector in parentheses has norm at least $\|b_k\|/2$, so $\|x_k\|\ge\tfrac12\|b_k\|/\lambda_{\max}(Q_{kk})=\tfrac12\tilde v_k\|b_k\|\,\sigma^2/(\sigma^2+\tilde v_kJ_k)$. Summing $\E[\|x_k\|^2\mathbf 1\{B_k\}]$ over $k$ gives the bound. Finally, $J_{\min}$ has the same lower-tail exponent $\beta_J$ as $J$, because $\PP(J\le x)\le\PP(J_{\min}\le x)\le K\,\PP(J\le x)$, so Lemma~\ref{lem:moments} gives matching orders.
\end{proof}

The lower bound on $\mathcal R$ shows which configurations dominate the regret: a single part with low information while all other parts are well measured. Such a part falls back on its conditional prior given the other parts, and $\tilde v_k\|b_k\|=\tilde v_k\|(\Sigma^{-1}\delta)_k\|$ is the size of its conditional shift, in agreement with Theorem~\ref{thm:decomp}.

\begin{proofof}{Proof of Proposition~\ref{prop:erasedexp}}
Apply the notation above to the visible block, with $\Sigma$ replaced by $\Sigma_{\Vis\Vis}$, $b=\Sigma_{\Vis\Vis}^{-1}\delta_\Vis$, and $x=(I-\Wv)\delta_\Vis=Q^{-1}b$. The upper bound follows from $\|\Kg x\|\le\|\Kg\|\|x\|$ and the upper bound of Theorem~\ref{thm:corr}. For the lower bound, fix $\epsilon$ and $B_k$ as in that proof, and consider the event $C_k=B_k\cap\{J_k\le\sigma^2/\tilde v_k\}$, whose probability is of order $(\sigma^2)^{\beta_J}$ because $B_k$ is independent of $J_k$. On $C_k$, the proof of Theorem~\ref{thm:corr} gives $\|x_k\|\ge\tilde v_k\|b_k\|/4$, and the block equation $Q_{-k,-k}x_{-k}=b_{-k}-Q_{-k,k}x_k$ gives $\|x_{-k}\|\le(\sigma^2/\epsilon)\big(\|b\|+\|\Sigma_{\Vis\Vis}^{-1}\|\,v_+\|b\|\big)$, where we used $\|x_k\|\le\|Q^{-1}b\|\le v_+\|b\|$. Hence $\|\Kg x\|\ge\sigma_{\min}\big((\Kg)_{\cdot k}\big)\|x_k\|-\|\Kg\|\|x_{-k}\|$, which is bounded below by a positive constant for $\sigma$ small enough. Therefore $\E\|\Kg x\|^2\gtrsim\PP(C_k)\asymp(\sigma^2)^{\beta_J}$, which matches the upper bound when $\beta_J<2$. Finally, $\E\|\Kg x+\eta\|^2\to\|\eta\|^2$ because $\E\|\Kg x\|^2\to0$.
\end{proofof}

% ==================================================================
\section{Proofs for Section~\ref{sec:selfmask}}\label{app:selfmask}
% ==================================================================

We first state the general non-identifiability result summarized in Section~\ref{sec:selfmask}.

\begin{proposition}[Non-identifiability of the conditional shift under self-masking]\label{prop:selfmask}
Suppose that a block $\Era$ is erased exactly when $\theta_\Era\notin\mathcal A$ for some set $\mathcal A$, and that $J$ does not depend on $\theta_\Era$ on this event. Then there exist target priors $\tgt_1,\tgt_2$ that induce the same distribution of $(M,J,y)$ but whose erasure-aware conditional means differ by $D$ on the erasure event, so that for any number of unlabelled target observations every estimator satisfies $\max_{i}\mathcal R_\Era(f;\tgt_i)\ge\tfrac14\,\PP(M_\Era=0)\,D^2$.
\end{proposition}

\begin{proof}
Let $\tgt_0$ be any target prior and write $\tgt_0(\theta)=\tgt_0(\theta_\Vis)\,\tgt_0(\theta_\Era\mid\theta_\Vis)$. For $i\in\{1,2\}$ define $\tgt_i$ to agree with $\tgt_0$ on $\{\theta_\Era\in\mathcal A\}$, and on $\{\theta_\Era\notin\mathcal A\}$ to replace $\tgt_0(\theta_\Era\mid\theta_\Vis)$ by a conditional density $h_i(\theta_\Era\mid\theta_\Vis)$ with the same total mass $\tgt_0(\theta_\Era\notin\mathcal A\mid\theta_\Vis)$ and with means that differ by $D$. The observable $(M,y)$ depends on $\theta$ only through $\theta_\Vis$, the indicator $\mathbf 1\{\theta_\Era\in\mathcal A\}$, and, when $\theta_\Era\in\mathcal A$, the value of $\theta_\Era$; these have the same joint law under $\tgt_1$ and $\tgt_2$, and so does any number of i.i.d.\ unlabelled samples. On the erasure event the two target Bayes estimators differ by $D$, so for any estimator $f$, $\max_i\E_{\tgt_i}\|f_\Era-f^{\tgt_i}_\Era\|^2\ge\tfrac12\sum_i\E\|f_\Era-f^{\tgt_i}_\Era\|^2\ge\tfrac14\PP(M_\Era=0)D^2$.
\end{proof}

\begin{proofof}{Proof of Theorem~\ref{thm:selfmask}}
\emph{Structure of the target Bayes estimator.} Under a target prior of the class, $\theta_\Vis$, $\varepsilon$, the information $\xi$, and the measurement noise are independent, and the observation $O=(\xi,y_\Vis,M_\Era,M_\Era y_\Era)$ is a function of them. On the event $M_\Era=0$, the observation reduces to $(\xi,y_\Vis)$ and the event itself, which is independent of $(\theta_\Vis,\xi,y_\Vis)$, so that $\E_{\tgt}[\theta_\Vis\mid O]=f^{t}_\Vis=f^{0}_\Vis+t\,w(\xi)$ as in the proof of Theorem~\ref{thm:hetero} and $\E_{\tgt}[\varepsilon\mid O]=h$, the mean of $\varepsilon$ on the complement of $\mathcal A$ under $\tgt$. Hence $f^{\tgt}_\Era=\mu_\Era+\Kg(f^{0}_\Vis-\mu_\Vis)+t\,\Kg w(\xi)+h$ on this event.

\emph{Second lower bound.} Two target priors with the same $t$ and with means $h_1,h_2\in\mathcal H$ of $\varepsilon$ on the complement of $\mathcal A$ induce the same law of $O$, because the law of $\varepsilon$ on $\mathcal A$ and the mass $q$ are the same and $\varepsilon$ enters $O$ only through $M_\Era$ and, when $M_\Era=1$, through $y_\Era$. For any estimator $f$ the two regrets therefore satisfy $\max_i\mathcal R_\Era(f;h_i)\ge\tfrac14q\|h_1-h_2\|^2$, and taking the supremum over pairs in $\mathcal H$ gives $\tfrac q4D^2$.

\emph{First lower bound.} Fix $h$ and consider $t=\pm\bar t$ with $\bar t^{\,2}=\min\big(\rho^2,1/(4(N+1)\lambda_0)\big)$. Conditionally on the information and the erasure indicator of the test observation, which have the same law under both hypotheses, every observation is obtained from $\theta_\Vis$ by a Markov kernel that does not depend on $t$, so by the data-processing inequality the Kullback--Leibler divergence between the two hypotheses is at most $(N+1)\KL\big(\mathcal N(\mu_\Vis+\bar tu_\Vis,\Sigma_{\Vis\Vis})\,\|\,\mathcal N(\mu_\Vis-\bar tu_\Vis,\Sigma_{\Vis\Vis})\big)=2(N+1)\bar t^{\,2}\lambda_0\le\tfrac12$. The pointwise inequality of the proof of Theorem~\ref{thm:minimax}, applied on the erasure event with $a=\bar t\,\Kg w(\xi_0)$, then gives $\max_\pm\mathcal R_\Era\ge\tfrac12\bar t^{\,2}\,\E\big[\|\Kg w(\xi_0)\|^2\mathbf 1\{M_\Era=0\}\big]=\tfrac12\bar t^{\,2}qA$, because the erasure is independent of $\xi_0$.

\emph{Upper bound.} Let $\hat t$ be the truncated weighted least-squares estimate of Theorem~\ref{thm:hetero}, computed from the visible parts of the unlabelled observations, let $h_c$ be the centre of the smallest ball that contains $\mathcal H$, whose radius is at most $D/\sqrt2$ by Jung's theorem, and let $f_\Era=\mu_\Era+\Kg(f^{\hat t}_\Vis-\mu_\Vis)+h_c$. On the erasure event, $f_\Era-f^{\tgt}_\Era=(\hat t-t)\Kg w(\xi_0)+(h_c-h)$, and since $\hat t$ is independent of the test observation, $\mathcal R_\Era\le2qA\,\E(\hat t-t)^2+2q\|h_c-h\|^2$. The bound on $\E(\hat t-t)^2$ from the proof of Theorem~\ref{thm:hetero}, and $\E(\hat t-t)^2\le\rho^2$ for $\hat t=0$, complete the proof.
\end{proofof}

\paragraph{Numerical check.}
With $\Sigma$, $u$, and the erased block of the numerical check in Appendix~\ref{app:minimax}, $q=0.1$, and $\mathcal H$ a segment of length $D$ along one coordinate of the erased block, we evaluated the worst-case regret of the estimator in the proof over $t\in\{0,\pm\rho/2,\pm\rho\}$ and the endpoints of $\mathcal H$, using the representation $f_\Era-f^{\tgt}_\Era=(\hat t-t)\Kg w(\xi_0)+(h_c-h)$ derived above and Monte Carlo draws of the information and of the unlabelled observations, for $\beta=0.4$, $\sigma\in\{0.25,1,4\}$\,cm, $D\in\{1,5\}$\,cm, and $N\in\{0,16,256\}$. The worst-case regret lies between the two bounds of Theorem~\ref{thm:selfmask} in all 18 configurations and equals, up to Monte Carlo error, the sum of the propagated term and $qD^2/4$, so that the constant of the second lower bound is attained when $\mathcal H$ is a segment.

% ==================================================================
\section{Experimental Details}\label{app:exp}
% ==================================================================

This section gives the full description of the setup summarized in Section~\ref{sec:exp-setup}, followed by dataset-specific details.

\paragraph{Datasets.}
We use two public datasets that differ in the form of the radar data they provide. \emph{mmRadPose} \cite{engel2025advanced} includes a raw-data release with the samples of a 60\,GHz radar with twelve virtual antenna channels and a range resolution of 14.8\,cm, recorded from twelve subjects who perform twelve actions at three body orientations relative to the sensor, together with motion-capture positions of 26 joints. Because the raw samples are available, we added complex Gaussian noise to them so as to attenuate the signal-to-noise ratio by $L\in\{0,3,6,12,18,24,30\}$\,dB. The resulting noise variance relative to the native level is $s^2(L)=1+\nu(10^{L/10}-1)$, where $\nu$ is the ratio between the estimated and the true native noise power ($\nu=1$ for an exact estimate); we report results for $\nu=1$ and for the value $\nu=0.22$ that best fits the risk curves. \emph{M4Human} \cite{fan2026m4human} provides processed radar intensity volumes with voxels of $5\times5\times10$\,cm for twenty subjects who perform fifty actions, with 22 body joints obtained from parametric body-model fits. We observe that these volumes are thresholded relative to the strongest return of each frame: the ratio between the smallest nonzero and the largest intensity of a frame has a median of 0.085, with 1st and 99th percentiles of 0.053 and 0.152. Weakly reflecting body parts therefore frequently vanish, which makes this dataset suited to the erasure phenomena of Section~\ref{sec:shift}. For analysis only, we label joint $k$ as \emph{erased} in a frame when the radar intensity within 12\,cm of its labelled position is zero; the label uses the ground truth and is not available to any estimator.

\paragraph{Estimators and shift protocol.}
On both datasets we trained convolutional networks that regress the 3D joint positions from a single radar frame, or from a short window of frames where stated, with the squared loss, whose population minimizer is the posterior mean. Subjects are split into disjoint training, validation, and test sets (8/2/2 subjects for mmRadPose and 14/2/4 for M4Human); architectures and training schedules are given in Appendix~\ref{app:exp}. To create a prior shift under an unchanged sensor, we trained each estimator either on a \emph{source} subset of the training frames or on a random subset of the same size drawn from all training frames, which we call the \emph{control}, and we evaluated both on the same test frames of a \emph{target} domain. On M4Human the source subsets restrict the actions to the thirty in-place actions (actions 1--30, with the fifteen actions 36--50, in which subjects move through the room, as targets) or restrict the body orientation, the horizontal angle between the facing direction of the body and the direction to the sensor (below $30^\circ$, with target orientations of at least $60^\circ$). Because subjects move in the target actions, the action shift also changes the position of the body relative to the sensor and hence the distribution of the measurements, which is not a pure prior shift. On mmRadPose the source subsets restrict or reweight the three orientations, as described in Section~\ref{sec:exp-exponents}. M4Human results are reported as mean $\pm$ standard deviation over three training seeds.

Because the target Bayes estimator of recorded data is unknown, we use the control as its proxy and report the \textbf{excess risk relative to the control}: the difference between the squared errors of the source-trained network and of the control on the same target frames ($G_1$), and the squared difference between their outputs ($G_2$). Both approximate the regret~\eqref{eq:regret} when the control is close to the target Bayes estimator; in the semi-synthetic benchmark we report the regret itself. Squared errors refer to root-relative joint positions per coordinate unless stated otherwise, and the mean per-joint position error (MPJPE) in absolute coordinates is used only as an auxiliary summary.

\paragraph{Reference quantities and semi-synthetic benchmark.}
Several predictions involve the shrinkage matrix $\Wv$ and the conditional gain $\Kg$ of Section~\ref{sec:shift}. We estimated the mean $\mu$ and covariance $\Sigma$ of root-relative poses from the training labels of each source subset and computed $\Kg=\Sigma_{\Era\Vis}\Sigma_{\Vis\Vis}^{-1}$ for every erasure pattern observed in the test frames, so that these quantities depend on the labels alone. To compare learned estimators with the exact Bayes estimator, we also built a semi-synthetic benchmark that combines real poses with a known information model. Poses are drawn from a kernel-smoothed empirical prior over 30{,}000 M4Human training poses (kernel width 4\,cm per coordinate); the information of each joint is $J=G_0S$ with $\PP(G_0\le x)=x^{\beta}$ and either Rayleigh ($S\sim\mathrm{Exp}(1)$) or constant ($S\equiv1$) scintillation; and a soft occlusion rule erases limb joints that lie behind the torso, which realizes the self-masking erasure of (A3) while keeping the information independent of the pose. Under this model the posterior is a Gaussian mixture, so the Bayes estimator is available in closed form, and the learned estimator is a multilayer perceptron trained on the same model (Appendix~\ref{app:exp}).

\paragraph{mmRadPose.}
The raw samples form, for each frame, a $4\times4$ grid of virtual channels (twelve active) with 64 fast-time and 128 slow-time samples. Noise was added to every active raw sample as i.i.d.\ circular complex Gaussian noise with variance $p_{\rm nat}(10^{L/10}-1)$, where $p_{\rm nat}$ is the native noise power estimated per recording from range bins far from the subject; two independent noise realizations were generated. Each frame was converted to the log power over 24 range bins (about 2.1 to 5.5\,m), 16 pooled Doppler bins, and an $8\times8$ angular grid obtained by a zero-padded two-dimensional Fourier transform over the virtual array, and frames were subsampled by a factor of two. The estimator is a 3D convolutional network with four convolutional blocks (64 to 128 channels) and a two-layer regression head, trained for 20 epochs with AdamW (learning rate $10^{-3}$, one-cycle schedule, batch size 256) on standardized joint coordinates, selecting the epoch with the lowest validation error. Subjects 1--8 were used for training, 9--10 for validation, and 11--12 for testing. In the orientation experiments, the source subsets contained either the an0 frames only (21{,}973 frames, 32.4\% of the training frames) or all an0 frames and a random 10\% of the an1 and an2 frames (26{,}528 frames); the controls were random subsets of the same sizes, and validation frames were filtered in the same way as the training frames. The sample-size control is a random subset of 9.94\% of all training frames, which contains the same number of an1 and an2 frames as the reweighted source. Seeds vary the network initialization and the order of the mini-batches, with the subsets fixed; the bootstrap resamples the 72 test recordings (subject, orientation, action, and repetition) 300 times. The parameter $\nu$ was selected by fitting a common $\nu$ to the per-joint risk curves of the full training set. The noise-independent term $A_0$ reported in Section~\ref{sec:exp-risk} comes from fits with a common exponent per joint across $T$; separate fits per joint and per $T$ give $A_0=7.44$\,cm for $T=1$, the value used as the unthresholded reference below.

\paragraph{Thresholding.}
To examine Proposition~\ref{prop:censor}, we thresholded the mmRadPose features before training, either relative to the strongest value of each frame or relative to the known noise power with margins of 3 and 12\,dB. Relative to the unthresholded features, the signal-relative threshold raised the noise-independent error from 7.44 to 9.56\,cm, with the largest relative loss at the highest signal-to-noise ratio (a factor of 1.31 at $L=0$) that vanished at $L=30$\,dB; the 3\,dB noise-relative threshold changed the error by a factor between 1.09 and 1.00, and the 12\,dB threshold by a factor that increased from 1.13 to 1.26 with the noise level.

\paragraph{M4Human.}
Each frame is a crop of $48\times48\times31$ voxels around the subject. The thresholding statistic of Section~\ref{sec:exp-setup} was computed over all frames of the training subjects as the ratio between the smallest nonzero and the largest voxel intensity of each frame. The orientation of a frame is the horizontal angle between the facing direction of the body, obtained as the cross product of the vector between the two hip joints with the vertical axis, and the direction from the pelvis to the sensor. Actions 1--30 are performed in place, actions 31--35 while seated, and actions 36--50 involve moving through the room. The estimator is a 3D convolutional encoder with seven convolutional layers (32 to 128 channels) and three pooling stages, followed by adaptive average pooling and a two-layer regression head for the 22 joints; it was trained for 15 epochs with the squared loss on standardized coordinates. Subjects 1--14 were used for training, 15--16 for validation, and 17--20 for testing. The source subsets contain 69{,}253 frames (actions 1--30) and 79{,}655 frames (orientation below $30^\circ$); the controls are random subsets of all training frames with fractions 0.601 and 0.691 (69{,}319 and 79{,}684 frames), drawn with a fixed seed so that only the network initialization and the order of the mini-batches vary across the three training seeds. The erasure label of joint $k$ is the sum of the radar intensity over the voxels within 12\,cm of the labelled joint position, each voxel being assigned to its nearest joint; joint $k$ is erased when this sum is zero. In the test frames, 5.8\% (action targets) and 7.2\% (orientation targets) of the joint instances are erased. For the learning curves, networks trained on 10\%, 25\%, 60\%, 69\%, and 100\% of the training frames reached test errors of 14.49, 13.20, 12.04, 12.02, and 12.09\,cm, respectively.

\paragraph{Gaussian reference quantities.}
For each source subset, $\mu$ and $\Sigma$ are the sample mean and covariance of the 63 root-relative joint coordinates of its training labels. The residual $r$ in Table~\ref{tab:propagation} was computed for every erasure pattern with at least one visible and one erased joint. Table~\ref{tab:propagation} reports the residual on the target frames of each shift. Over all test frames of the four networks of seed 0, replacing $\Kg$ by $\Sigma_{\Era\Vis}(\Sigma_{\Vis\Vis}+\tilde\sigma^2I)^{-1}$ increased the residual share monotonically in $\tilde\sigma$, from 0.028--0.039 at $\tilde\sigma=0$ to 0.077--0.119 at $\tilde\sigma=6$\,cm and 0.236--0.426 at $\tilde\sigma=30$\,cm. The comparison of the mean target error with $-(I-\Wv)\delta$ used $\Wv=\Sigma(\Sigma+\tilde\sigma_{\rm s}^2I)^{-1}$, where the shrinkage noise level $\tilde\sigma_{\rm s}$ (18 to 22\,cm) was fitted on the source-domain validation frames by regressing the network outputs on the labels, and $\delta$ is the difference between the mean target label and $\mu$. This quantity describes how far the networks shrink towards the prior and differs from the noise level of the surrogate measurement model below, which is chosen to reproduce the error of the control networks. Estimating $\delta$ from the networks' outputs by inverting $\Wv$ in all directions increased the target error for every network, because the inversion amplifies the output noise of the networks in directions in which the prior variance, and hence the shrinkage factor, is small; for the orientation shift, restricting the inversion to the leading 2 to 10 principal directions of the prior changed the visible-joint error by at most 0.35\,cm and increased the erased-joint error, and 20 directions increased both errors. For the action shift, the same restriction changed both errors by less than 0.25\,cm with 2 or 5 directions and increased them with 10 or 20 directions.

\paragraph{Semi-synthetic benchmark.}
Poses are $\theta=x_i+h\xi$ with $x_i$ drawn uniformly from 30{,}000 root-relative training poses, $\xi$ standard Gaussian, and $h=4$\,cm. A limb joint is occluded with probability $\varsigma((d-8)/3)\,\varsigma((18-|l|)/3)\,\varsigma((z+15)/3)\,\varsigma((z_{\rm neck}-z)/3)$, where $\varsigma$ is the logistic function, $d$ and $l$ are its depth and lateral offsets from the torso in centimeters, and $z$ is its height relative to the root; every joint is in addition erased independently with probability 0.02, and the erasure depends only on the center $x_i$, which makes the posterior an exact Gaussian mixture. Under this rule 1.7\% of limb joints are occluded for orientations below $30^\circ$ and 15\% for orientations of at least $60^\circ$ (32\% for the wrists). The Bayes estimator is the mixture posterior mean. The learned estimator is a multilayer perceptron with three hidden layers of width 512 that receives the precision-weighted observation $a_k y_k$ with $a_k=(J_k/\sigma^2)/(J_k/\sigma^2+1/400)$, the mask, and $\log(J_k/\sigma^2)$; it was trained for 600 epochs with fresh noise in every epoch. The target prior in the shift experiments is the corresponding mixture over 30{,}000 training poses with orientation of at least $60^\circ$.

\paragraph{Additional semi-synthetic experiments.}
For the rate experiment of Section~\ref{sec:exp-adaptation}, the target prior consists of the 30{,}000 source centers translated by $\delta_0$; with pose-independent erasure, the erasure probability of each joint equals the average probability of the self-masking rule over the target centers (10.4\% for limb joints). The precision weights are $1/(v_k+\sigma^2/J_k)$, with $v_k$ the prior variance of joint $k$ averaged over coordinates; these weights depend only on $J$, so that the weighted mean is unbiased when erasure does not depend on the pose. Each value of $N$ was repeated five times on 3{,}000 test observations; for $N=1$ the estimation error of the 63-dimensional mean exceeds the shift itself, so the regret first increases before it decreases from $N=4$ onwards. For the pose-dependent information, the persistent gain of joint $k$ is $c_k(x)G_0$ with $c_k(x)=0.1+0.9\,(1-\cos^2\psi_k)$, where $\psi_k$ is the angle between the segment from the parent of joint $k$ to joint $k$ and the depth axis, $G_0=U^{1/\beta}$, and there is no scintillation, so that $J$ has density $\beta J^{\beta-1}c_k(x)^{-\beta}$ on $(0,c_k(x)]$ given the center $x$; the exact Bayes estimator multiplies the mixture weights by this density.

\paragraph{Factorization experiments.}
In the factorization experiments of Section~\ref{sec:exp-adaptation}, the test observations and the random numbers are shared across noise levels, and the directional estimate is the precision-weighted projection $\hat t=\sum_{i,k}w_{ik}\,u_k^\top(y_{ik}-\mu_k)/\sum_{i,k}w_{ik}\|u_k\|^2$ over the visible joints, clipped to $[-2\|\delta_0\|,2\|\delta_0\|]$, with $u=\delta_0/\|\delta_0\|$ and the weights $w_{ik}=1/(v_k+\sigma^2/J_{ik})$ defined above; for $\beta_J=1.5$ the test set contains 30{,}000 poses. For the pose-dependent information with scintillation, the density of $Z=G_0S$ is computed by numerical integration, $f_Z(z)=\int_0^1\beta g^{\beta-1}f_S(z/g)\,g^{-1}\,dg$ with $f_S$ the Gamma density of shape $m$ and mean one, and the likelihood of $J_k$ given a center $x$ is $f_Z(J_k/c_k(x))/c_k(x)$. The method of moments evaluates the expectation of the projection statistic at nine values of $t$ in $[-2\|\delta_0\|,2\|\delta_0\|]$ with $10^6$ simulated observations each and common random numbers, and inverts this monotone function by linear interpolation; each value of $N$ was repeated 20 times. Without scintillation, the likelihood of $J$ has the pose-dependent support $(0,c_k(x)]$, the family of observation laws is not differentiable in quadratic mean, and the empirical propagation factor is not constant across $N$: the erased-part regret decreases roughly in proportion to $|\hat t-t|$ rather than to $(\hat t-t)^2$, as expected for a parametric family whose support depends on the parameter. The recorded-shift experiment uses 30{,}000 source training poses as the source prior; the target frames of the test subjects (5{,}322 for the orientation shift and 9{,}820 for the action shift) are split at random into three equal parts, with at most 3{,}000 test frames; erasure follows the recorded energy of each frame as in the Bayes reference below; and each value of $N$ was repeated five times.

\paragraph{Discriminating analyses.}
The residual with respect to the target prior in Table~\ref{tab:propagation} uses the mean and covariance of the target-domain training labels. Across joints, the observed excess error of erased joint instances is correlated with the transmitted term (Pearson $0.96$ and $0.93$ for the two shifts), but it is correlated almost as strongly with the excess error of the same joint when it is visible ($0.95$ and $0.95$) and with its prior variance ($0.93$ and $0.85$), so we do not use these correlations as evidence. For the representation analysis, the outputs on source-domain validation frames were modelled as $\mu+W(\theta-\mu)+\zeta$ with $W=\Sigma(\Sigma+\tilde\sigma_{\rm s}^2I)^{-1}$ and $\zeta$ of covariance $H$ (trace 1{,}352 and 1{,}161\,cm$^2$); with $u$ the normalized difference of the mean labels of the two domains, $\lambda^h_u/\lambda_u=0.78$ and $0.59$ for the action and orientation shifts.

\paragraph{Energy profile of M4Human.}
The lower-tail exponent of the positive per-joint energy was obtained by regressing $\log F(x)$ on $\log x$ at the 0.5\% to 10\% quantiles of the positive values over all test frames, giving 1.23 (torso), 1.09 (head), 1.32 (legs), 1.10 (feet), 1.10 (arms), 1.30 (wrists), and 1.08 for all joints. Because the thresholding sets the energy of the weakest returns to zero, this estimate describes the positive part above the threshold and not the lower tail of the information before thresholding.

\paragraph{Bayes reference for the decomposition of the regret.}
The shares reported in Section~\ref{sec:exp-scope} compare the regret of the M4Human networks with that of an empirical-prior Bayes estimator under a surrogate in which each visible joint is observed with Gaussian noise of standard deviation 35\,cm per coordinate and erased joints are unobserved, using 30{,}000 source and 30{,}000 control training poses as the two priors. At this noise level the surrogate approximately reproduces the per-axis error of the control networks. The shares depend on this choice for the orientation shift: with 50\,cm instead of 35\,cm they become 0.70 (action) and 0.34 (orientation) for seed 0, so the qualitative contrast between the two shifts is preserved while the orientation share is determined only to within about 0.1.

% ==================================================================
\section{Additional Experimental Results}\label{app:more}
% ==================================================================

This section gives the full versions of the analyses summarized in Section~\ref{sec:experiments}, in the same order.

\subsection{Risk law}\label{app:more-risk}

\begin{table}[h]
  \caption{The capped functional reproduces the exact Bayes risk (semi-synthetic benchmark with Rayleigh scintillation). Mean squared error of visible joints in cm$^2$ per joint, and local slope with respect to $\log\sigma^2$ between the two smallest noise levels.}
  \label{tab:capped}
  \vskip 0.05in
  \footnotesize
  \centering
  \setlength{\tabcolsep}{3pt}
  \begin{adjustbox}{max width=\linewidth,center}
  \begin{tabular}{@{}l|cccc|c@{}}
    \Xhline{1.2pt}
    \toprule
    Estimator & $\sigma=0.03$ & $\sigma=0.125$ & $\sigma=0.5$ & $\sigma=2$ & Local slope \\
    \midrule
    \multicolumn{6}{@{}l}{\emph{$\beta=0.4$ (information exponent $\beta_J=0.4$)}} \\
    \quad Exact Bayes risk & 1.90 & 5.80 & 16.2 & 41.6 & 0.40 \\
    \rowcolor{oursbg}
    \quad \textbf{Capped functional} & 2.07 & 6.26 & 16.9 & \textcolor{worst}{33.7} & \textbf{0.39} \\
    \multicolumn{6}{@{}l}{\emph{$\beta=1.5$ (Rayleigh tail, $\beta_J=1$)}} \\
    \quad Exact Bayes risk & 0.057 & 0.633 & 4.96 & 23.2 & 0.86 \\
    \rowcolor{oursbg}
    \quad \textbf{Capped functional} & 0.061 & 0.671 & 5.28 & \textcolor{worst}{20.4} & \textbf{0.86} \\
    \bottomrule
  \end{tabular}
  \end{adjustbox}
  \par\vspace{2pt}{\scriptsize Shaded: prediction of Theorem~\ref{thm:exponent}; bold: local slope of the prediction; red: deviation of more than 10\% from the exact Bayes risk, which occurs only at the largest noise level.\par}
  \vskip -0.1in
\end{table}

Table~\ref{tab:capped} compares the exact Bayes risk of visible joints in the semi-synthetic benchmark with $3\,\E\min(v,\sigma^2/J)$, in which a single constant $v$ is fitted for each $\beta$. For $\beta=1.5$ the information inherits the Rayleigh tail of $S$, so Theorem~\ref{thm:exponent} predicts the exponent $\min(\beta,m,1)=1$ with a logarithmic correction; the slow approach of the local slope (0.86) to one is the signature of this correction rather than a deviation from the theorem.

\textbf{On recorded data the risk decreases with the signal-to-noise ratio at a rate well below the parametric one.} On mmRadPose, fitting $\mathrm{err}^2=A_0^2+A_1^2s^{2\gamma}$ separately for each joint gave median exponents between 0.26 and 0.46 for every $\nu\in[0.1,10]$, so the conclusion $\gamma<1$ does not depend on the uncertain native noise level. These exponents are consistent with the information-limited regime of Theorem~\ref{thm:exponent}. An exponent below one can also arise from a suboptimal estimator or from the approach of the risk to the prior variance at high noise levels; the semi-synthetic results above show that the capped functional produces such exponents for the exact Bayes estimator itself. With $T=1,2,4,8$ consecutive frames as input, the median fitted exponent remained between 0.33 and 0.43. Fitting a common exponent for each joint across $T$, the noise-dependent part of the risk shifted by a median of 3.1, 5.9, and 7.7\,dB for $T=2,4,8$, close to pure noise averaging (3.0, 6.0, and 9.0\,dB) and smaller than the 5.5, 9.5, and 13.0\,dB that Corollary~\ref{cor:shift} gives for independent Rayleigh scintillation with $\beta=0.4$. These observations agree with Corollary~\ref{cor:shift}, but they do not isolate the role of scintillation, because strongly correlated scintillation produces the same pure shift; they indicate that consecutive frames of these recordings provide little scintillation diversity. The noise-independent term $A_0$ decreased from 7.58\,cm for $T=1$ to between 6.58 and 6.83\,cm for $T\ge2$, which we attribute to the temporal context available to the network rather than to the reduction of scintillation-induced erasures in Proposition~\ref{prop:erasure}.

\textbf{The two datasets place their low-information mass differently.} An independent estimate of $\beta$ from the received energy is not available for mmRadPose, whose recordings do not provide the pose of the sensor relative to the body. On M4Human, the positive part of the per-joint energy has a lower-tail exponent between 1.1 and 1.3 across body parts, while the relative thresholding converts the weakest returns into erasures, which affect 5.8--7.2\% of the joint instances in the target domains (Appendix~\ref{app:exp}). In the terms of Section~\ref{sec:risk}, the low-information mass of mmRadPose lies in a continuous lower tail, whereas that of M4Human is concentrated in an erasure atom, which is why the following subsections use M4Human for the erasure structure and mmRadPose for the dependence on the noise level. Appendix~\ref{app:exp} reports the corresponding experiment on thresholding, in which a threshold relative to the strongest return raised the noise-independent error while a threshold 3\,dB above the noise level was nearly lossless, in agreement with Proposition~\ref{prop:censor}.

\subsection{Linear source-conditional structure}\label{app:more-prop}

\textbf{Under both prior shifts in M4Human, the trained networks behave as linear source-conditional estimators, and the excess error of erased joints is dominated by the propagated term of Corollary~\ref{cor:gauss}.} Table~\ref{tab:propagation} summarizes the evidence. The first row measures the learning residual $r$ of~\eqref{eq:identity}: on the target domain, the outputs of the networks for erased joints coincide with $\mu_\Era+\Kg(f_\Vis-\mu_\Vis)$, evaluated at their own visible-part estimates $f_\Vis$, up to 1.7\% (action shift) and 0.7\% (orientation shift) of their squared error. This structure is specific to the prior on which a network was trained: the same outputs deviate from the conditional structure of the target prior by 3.0\% and 5.3\% of the squared error, and the control networks follow the conditional structure of their own training prior up to 1.6\% and 1.3\%. The residual is also smallest for the noiseless gain $\Kg$ and increases when $\Kg$ is replaced by a gain computed with a nonzero measurement noise (Appendix~\ref{app:exp}). The networks thus apply the conditional gain of their training prior to their own visible estimates, which is the structure that Corollary~\ref{cor:gauss} attributes to the source Bayes estimator of the linear-Gaussian submodel; Appendix~\ref{app:scope} explains why this structure need not coincide with Bayes optimality.

Because $r$ is small, the error of a network on an erased joint splits, as in~\eqref{eq:identity}, into the visible-part error transmitted through $\Kg$, a conditional term $c_0=\mu_\Era+\Kg(\theta_\Vis-\mu_\Vis)-\theta_\Era$ that depends on the poses and on the training prior but not on the network, the residual, and a cross term. For the excess error of the source-trained network over the control, summed over erased joint instances, the transmitted term contributes $1.04\pm0.01$ (action shift) and $1.14\pm0.01$ (orientation shift) of the total, the conditional term $0.07\pm0.01$ and $0.24\pm0.01$, the residual at most $0.02$, and the cross term the remainder ($-0.13$ and $-0.38$). The larger conditional term of the orientation shift is consistent with a change of the conditional structure, $\eta\ne0$, under a change of body orientation. The per-part amplification ratio, the transmitted error of an erased joint divided by the mean squared error of a visible joint, is the empirical counterpart of $\bar\kappa(u)$ in Theorem~\ref{thm:minimax}, computed from errors rather than regrets. It increases along the kinematic chain of the arm from shoulders to elbows to wrists and exceeds one for elbows and wrists. An erased wrist therefore inherits a larger error than the average visible joint, as the theory anticipates for distal parts whose conditional prior depends strongly on proximal ones.

Table~\ref{tab:propagation} omits the following auxiliary quantities. The excess mean per-joint position error (MPJPE, absolute coordinates) of the source-trained networks over the controls is $7.57\pm0.75$ (action shift) and $17.16\pm0.30$\,cm (orientation shift) for erased joints and $3.89\pm0.31$ and $7.26\pm0.05$\,cm for visible joints, and erased joints account for 0.107 and 0.156 of the excess while they make up 0.058 and 0.072 of all joint instances. The target MPJPE of the source-trained networks and of the controls is $18.96\pm0.21$ and $14.86\pm0.18$\,cm (action shift) and $24.12\pm0.09$ and $16.14\pm0.16$\,cm (orientation shift).

The visible-part deviation points against the shift, as a shrinkage bias does. Within the leading principal subspaces of the source prior, the mean error of the source-trained networks on the target has cosine similarities between 0.92 and 0.99 with the shrinkage bias $-(I-\Wv)\delta_\Vis$ of Corollary~\ref{cor:gauss} and between 0.87 and 0.98 with $-\delta_\Vis$ itself (seed 0); because the two directions nearly coincide in these subspaces, the direction alone does not distinguish shrinkage from other forms of incomplete adaptation. The magnitude of the mean error is 1.4 to 4.8 times larger than predicted with the noise level fitted on the source domain, which indicates that the networks extract less information from target-domain inputs than from source-domain inputs and therefore shrink more strongly towards the source prior. Such a change of the effective measurement model lies outside the prior-shift setting and contributes to the coverage failures discussed in Section~\ref{sec:exp-scope}.

\subsection{Accuracy and robustness exponents}\label{app:more-exp}

\textbf{The separation of exponents in Theorem~\ref{thm:exponents} holds for the exact Bayes estimator in all three regimes.} To isolate the persistent information profile, we removed scintillation in the semi-synthetic benchmark ($S\equiv1$), so that $\beta_J=\beta$. Table~\ref{tab:exponents} shows that the risk exponent saturates at one while the regret exponent continues to grow up to two, as predicted by $\min(\beta_J,1)$ and $\min(\beta_J,2)$; with Rayleigh scintillation, which caps $\beta_J$ at one, the regret exponent (0.93) still exceeds the risk exponent (0.81) for $\beta=1.5$. These results are obtained with a correlated, multimodal pose prior and self-masking erasure, which are more general than the assumptions under which the theorem is proved. They also persist when the information depends on the pose: with a persistent gain $c_k(x)\,G_0$ in which $c_k(x)\in[0.1,1]$ decreases as the segment of part $k$ aligns with the line of sight, and with the exact Bayes estimator using the resulting likelihood of $J$, the local risk slopes are 0.37--0.41 and 0.81--0.99 for $\beta=0.4$ and $1.5$, the regret slopes are 0.39--0.40 and 1.37--1.62 for $\sigma$ between 0.06 and 0.5\,cm, below the onset of saturation, and the erased-part regret does not change with $\sigma$ (Appendix~\ref{app:exp}).

\textbf{On recorded data, the excess risk grows with the noise level at a rate comparable to that of the risk when the shift reweights a common support.} For mmRadPose, which Section~\ref{sec:exp-risk} places in the information-limited regime, Theorem~\ref{thm:exponents} predicts that the regret grows with the noise level at the same rate as the risk. We tested this with a source subset that keeps all frames of one orientation (an0) and 10\% of the frames of the other two orientations, so that the target orientations remain within the support of the source prior and the density ratio between the priors is bounded by ten. Figure~\ref{fig:support} (left) shows that the excess risk increases from $29.0\pm1.2$ to $80.4\pm6.0$\,cm$^2$ per coordinate between $L=0$ and 30\,dB (three seeds). Fitting $A_0^2+A_1^2s^{2\gamma}$ to the pooled errors gives an exponent of $0.23\pm0.04$ for the excess risk against $0.33\pm0.01$ for the risk of the control when $\nu=1$, and $0.20\pm0.00$ against $0.24\pm0.00$ when $\nu=0.22$; for seed 0, bootstrap resampling of the recordings gives 90\% intervals of $[0.23,0.31]$ and $[0.29,0.37]$ for $\nu=1$. These pooled fits of networks trained on 39\% of the training frames lie below the per-joint medians of Section~\ref{sec:exp-risk}, and across body parts the exponents of the excess risk follow the ordering of the risk exponents, from 0.44--0.47 for the torso and the head to 0.19--0.29 for the feet (seed 0).

Because the source subset contains only 10\% of the target-orientation frames, part of this excess can arise from the smaller number of target examples rather than from the prior shift. A control trained on a uniform random subset with the same number of target-orientation frames, and hence without a prior shift, has an excess risk of 22.5\,cm$^2$ at $L=0$, about three quarters of that of the reweighted source, but its excess does not grow with the noise level (fitted exponent 0.05, values between 22.5 and 41.1\,cm$^2$). The growth of the excess risk with the noise level is therefore attributable to the prior shift, whereas its level at high signal-to-noise ratios largely reflects the size of the target sample. With this qualification, increasing the signal-to-noise ratio improves robustness to this population change at a rate comparable to, and slightly below, the rate at which it improves accuracy, as Theorem~\ref{thm:exponents} predicts for $\beta_J<1$.

The same experiment with a source that contains no frames of the target orientations shows where this prediction stops applying (Figure~\ref{fig:support}, right). The excess risk is then $246\pm1$\,cm$^2$ per coordinate at $L=0$, four to five times the risk of the control, and it remains constant up to 12\,dB before decreasing to $189\pm3$\,cm$^2$ at 30\,dB (fitted exponent $0.02$ for all three seeds). An excess risk that does not grow with the noise level is not consistent with shrinkage alone, whose bias increases with the noise. It is consistent with a coverage failure, in which a network that has not observed the target orientations misreads their measurements and relies less on them as they become noisier. The two experiments together delineate the scope of Theorem~\ref{thm:exponents}: shrinkage bias dominates when the source prior covers the target, and coverage failures dominate when it does not.

\subsection{Adaptation}\label{app:more-adapt}

\textbf{The regret does not decrease with the number of source samples.} Theorem~\ref{thm:minimax} bounds the regret from below independently of the source sample size. In the semi-synthetic benchmark with $\sigma=1$\,cm, $\beta=0.4$, and Rayleigh scintillation, the regret of a network trained on the source under the orientation shift was 87.2, 85.6, and 89.5\,cm$^2$ for visible joints and 316.6, 300.1, and 309.6\,cm$^2$ for erased joints when the number of distinct source poses was 3{,}000, 10{,}000, and 30{,}000, respectively. These values lie below the regret of the exact source Bayes estimator at the same noise level (about 108 and 530\,cm$^2$), so the network does not reproduce the source Bayes estimator in this benchmark, yet its regret does not depend on the amount of source data either. On M4Human, the in-distribution error of the networks also saturated at about 60\% of the training data (Appendix~\ref{app:exp}), so the regret reported in Table~\ref{tab:propagation} is not a consequence of insufficient training data.

\textbf{Unlabelled target data remove the regret at rate $1/N$, and self-masking erasure limits this correction.} We tested Theorem~\ref{thm:minimax} in the semi-synthetic benchmark with a target prior obtained by translating the source prior by the difference $\delta_0$ between the mean poses of the two orientation domains ($\|\delta_0\|=79.6$\,cm over the 63 coordinates), $\sigma=4$\,cm, $\beta=0.4$, and Rayleigh scintillation. The adapted estimator is the exact Bayes estimator under the source prior translated by $\hat\delta$, where $\hat\delta$ is the precision-weighted mean of the visible coordinates of $N$ unlabelled target observations minus the source mean, truncated to the radius $\|\delta_0\|$ of the shift class. When erasure does not depend on the pose, with per-joint rates matched to the self-masking rule, the regret relative to the exact target Bayes estimator decreases from 141 to 0.17\,cm$^2$ for visible joints and from 422 to 0.45\,cm$^2$ for erased joints as $N$ increases from 4 to 4{,}096, with fitted slopes of $-1.00$ and $-1.01$ in $\log N$ for $N\ge64$, as the theorem predicts. Under self-masking erasure, the same correction levels off at 1.82 and 8.50\,cm$^2$, eleven and nineteen times the values without self-masking, with slopes of $-0.47$ and $-0.33$. The reason is that the visible observations of a part are selected by the erasure mechanism, so their mean is a biased estimate of the target mean in the region where the part is erased; Proposition~\ref{prop:selfmask} states the corresponding limit for all estimators when the shift of the conditional prior is not parametric.

\textbf{The noise level and the number of target observations enter the regret as separate factors.} Theorem~\ref{thm:hetero} and Corollary~\ref{cor:joint} predict that the regret is the product of a propagation factor, which depends on the noise level, and an estimation factor, which decreases as $1/N$. We repeated the experiment without self-masking for $\sigma$ between 0.06 and 8\,cm and $N\in\{64,256,1024,4096\}$, estimating the shift either as a full vector, as above, or along the known direction $\delta_0/\|\delta_0\|$, which corresponds to the shift class of Theorem~\ref{thm:hetero} (40 repetitions, with the radius of the shift class set to $2\|\delta_0\|$ so that the true shift lies in its interior). Besides the configuration above ($\beta=0.4$ with Rayleigh scintillation, $\beta_J=0.4$), we used $\beta=1.5$ without scintillation ($\beta_J=1.5$). At every noise level and for both estimates, the regret decreased with $N$ with fitted slopes between $-0.89$ and $-1.09$ in $\log N$. Its ratio to the squared error of the estimated shift, an empirical propagation factor, varied across $N$ by at most 1\% (coefficient of variation) for the directional estimate, and an additive model for the logarithm of the regret in $\sigma$ and $N$, without interaction, explains at least 99.7\% of its variance in every configuration. For visible joints, the local slope of the propagation factor in $\log\sigma^2$ is 0.41 to 0.42 for $\sigma\le0.125$\,cm when $\beta_J=0.4$, and it decreases as $\sigma^2$ approaches the variance of the kernel prior (16\,cm$^2$). When $\beta_J=1.5$, it lies between 1.42 and 1.61 for $\sigma$ between 0.06 and 1\,cm and rises to 1.71 only in the smallest interval, where even 30{,}000 test poses contain less than one expected draw with information below $\sigma^2/v$; Appendix~\ref{app:minimax} shows the same effect in the Gaussian model and its disappearance with a larger sample. For erased joints, the propagation factor changes by less than a factor of 1.7 over the whole range, because translating a multimodal prior also changes its conditional structure, and the resulting conditional-shift component, which Section~\ref{sec:joint} predicts to be removed by target data but not by measurement precision, dominates the propagated part.

\textbf{The factorization persists when the information depends on the pose, whereas adaptation that ignores this dependence is biased.} Proposition~\ref{prop:lan} predicts the product structure also when the pattern and the information depend on the pose. We let the information be $J_k=c_k(\theta)\,G_k\,S_k$, with the orientation-dependent gain $c_k$ of Appendix~\ref{app:exp}, $G_k=U_k^{1/\beta}$, and scintillation $S_k$ of Nakagami parameter $m$, so that the likelihood of $J$ is smooth in the pose, and computed the exact Bayes estimator, including the likelihood of $J$, for $(\beta,m)=(0.4,1)$ and $(1.5,2)$, that is, $\beta_J=0.4$ and $1.5$. The shift was estimated along the known direction either by the precision-weighted projection used above, which treats $J$ as an exogenous weight, or by a simulated method of moments that inverts the expectation of the same statistic under the model. For both estimates, the empirical propagation factor varied across $N$ by at most 3\% for visible joints and 2.6\% for erased joints, and its local slope in $\log\sigma^2$ for visible joints reached 0.41 ($\beta_J=0.4$) and 1.54 ($\beta_J=1.5$) at the smallest noise levels. The two estimates differ in the estimation factor. The precision-weighted projection is biased, by an amount that increases with the noise level (from 0.07 to 0.91\,cm for $\beta_J=0.4$ as $\sigma$ increases from 0.06 to 2\,cm, with $\|\delta_0\|=79.6$\,cm), because weighting by $J$ favours poses whose segments are oriented favourably; its regret therefore decreases more slowly than $1/N$, with slopes between $-0.84$ and $-0.50$. The method of moments removes the bias and restores slopes between $-0.85$ and $-1.08$, with a squared error of the shift at $N=4096$ that does not depend on $\sigma$.

\textbf{On recorded poses and shifts, unlabelled data correct the low-order part of the shift, up to a selection bias on erased parts.} The previous experiments use shifts that are translations by construction. To examine a recorded shift, we combined the empirical M4Human priors with the recorded erasure patterns of each frame and a Gaussian surrogate measurement of the visible joints (standard deviation $\tau$ per coordinate, as in Appendix~\ref{app:exp}). The target frames of the test subjects were split into three disjoint parts that serve as the target prior, as the pool of unlabelled observations, and as test frames. For the orientation shift with $\tau=10$\,cm, the regret of the source Bayes estimator relative to the target Bayes estimator is 263 and 676\,cm$^2$ per joint for visible and erased joints. Translating the source prior by the exact difference of the prior means reduces it to 153 and 405\,cm$^2$, so that about 40\% of the regret is translational and the remainder is a change of the shape of the prior that lies outside the shift class of Section~\ref{sec:joint}. With the translation estimated from unlabelled observations, the regret decreases with $N$ and levels off at 155 and 470\,cm$^2$: the visible joints recover almost all of the translational part, whereas the erased joints retain an additional 65\,cm$^2$, because the mean of the visible observations of a joint is biased by the dependence of its erasure on the pose, the selection effect that underlies Proposition~\ref{prop:selfmask}. The same pattern holds with $\tau=35$\,cm (176 and 417\,cm$^2$ against 175 and 329\,cm$^2$ for the exact translation). Enlarging the shift class to affine maps of the source prior, which match the first two moments of the target prior, captures most of the remaining regret: the exact affine map reduces the regret to 99 and 220\,cm$^2$ with $\tau=10$\,cm, that is, by 63\% and 68\% (81\% and 87\% with $\tau=35$\,cm), and an affine map estimated from all unlabelled observations reaches 104 and 292\,cm$^2$, again with an additional selection bias on erased joints. For the action shift, neither the exact translation nor the exact affine map reduces the regret with $\tau=10$\,cm (from 84 to 104 and 110\,cm$^2$ for visible joints), which indicates that this shift lies outside low-order parametric families, in agreement with the larger share of coverage failures reported in Section~\ref{sec:exp-scope}.

\textbf{A correction based on the theory transfers to erased parts, provided the shift can be estimated from the representation.} The estimator that attains the upper bound of Theorem~\ref{thm:minimax} corrects the visible parts by $(I-\Wv)\hat\delta_\Vis$ and the erased parts by $\Kg(I-\Wv)\hat\delta_\Vis$ for an estimate $\hat\delta$ of the shift. Applied to the source-trained network under the orientation shift with the target mean supplied as $\hat\delta$, this correction reduced the mean Euclidean error of root-relative joint positions on the target from 20.64 to 16.56\,cm for visible joints and from 35.63 to 30.77\,cm for erased joints (seed 0). Because the orientation shift also changes the covariance and the conditional structure of the poses, this experiment illustrates the mechanism rather than the setting of the theorem; the improvement on erased joints arises entirely through $\Kg$, since these joints carry no measurement. Estimating $\hat\delta$ from the networks' outputs on unlabelled target frames, after inverting the shrinkage within the two to ten leading principal directions of the prior, changed the error of visible joints by less than 0.4\,cm and did not reduce that of erased joints, because the mean output of the networks moved little in the direction of the shift; inverting the shrinkage in all directions amplified the networks' own output noise in directions of small prior variance (Appendix~\ref{app:exp}). Corollary~\ref{cor:repr} accounts for part of this failure but not for all of it. Fitting the representation model of the corollary to the source-domain outputs of the networks, with the shrinkage and the residual covariance $H$ estimated on validation frames, the outputs retain 78\% (action shift) and 59\% (orientation shift) of the Fisher information about the direction of the shift (Appendix~\ref{app:exp}). The larger obstacle is that the networks shrink more strongly on the target domain than on the source domain, as noted in Appendix~\ref{app:more-prop}, so that an adaptation step calibrated on the source underestimates the shift; adaptation is therefore better applied to the raw observations or to representations formed before the shrinkage. For the action shift, the same correction with the target mean supplied changed the errors by less than 1\,cm (14.96 to 14.43\,cm and 25.44 to 24.78\,cm), in line with the larger share of coverage failures for unseen actions discussed in Appendix~\ref{app:scope}.

\textbf{The erased-part regret contains a component that measurement precision does not remove.} The conditional-shift term of Theorem~\ref{thm:decomp} predicts such a component, and Proposition~\ref{prop:erasedexp} predicts that the remaining propagated term vanishes as the noise decreases. In the semi-synthetic benchmark with Rayleigh scintillation and $\beta=0.4$, the regret of the source Bayes estimator on erased joints changed by less than 25\% (from 539 to 413\,cm$^2$) as $\sigma$ increased from 0.06 to 4\,cm, whereas the regret on visible joints increased seventeenfold (from 12.4 to 211\,cm$^2$). The slight decrease of the erased-part regret at higher noise levels indicates that the propagated term and the conditional shift partly cancel in this benchmark. The conditional-shift term is present whether or not erasure is self-masking; Proposition~\ref{prop:selfmask} adds that under self-masking it cannot be removed by unlabelled target data either.

% ==================================================================
\section{Scope, Implications, and Further Open Problems}\label{app:scope}
% ==================================================================

This section gives the full versions of the discussion in Section~\ref{sec:discussion}.

\paragraph{Scope of the decomposition.}
The experiments also indicate which part of the regret the theory accounts for. Using an empirical-prior Bayes estimator under a Gaussian measurement surrogate as a reference (Appendix~\ref{app:exp}), the part of the M4Human excess error that exceeds the regret of a Bayes estimator exposed to the same prior shift is $0.26\pm0.01$ of the total for the orientation shift but $0.71\pm0.03$ for the action shift (mean $\pm$ standard deviation over seeds; the dependence on the surrogate is discussed in Appendix~\ref{app:exp}). Prior shift, in the sense of Section~\ref{sec:shift}, therefore accounts for most of the excess error when the population changes in orientation, whereas coverage failures account for most of it when the target actions, in which subjects move through the room, produce body configurations and positions that the source data do not contain, in agreement with the contrast in Figure~\ref{fig:support}. This reference depends on the surrogate measurement model, and the theory of Section~\ref{sec:shift} does not describe coverage failures. In addition, the linear form of identity~\eqref{eq:identity} is specific to Gaussian priors: in the semi-synthetic benchmark, where the prior is multimodal and erasure is self-masking, the Bayes estimator is nonlinear and the linear residual is large, although the general decomposition of Theorem~\ref{thm:decomp} continues to hold. That the networks trained on M4Human nevertheless follow the linear structure closely, and that the semi-synthetic network attains a lower regret than the exact source Bayes estimator, indicate that the linear structure reflects an inductive bias of the estimators rather than Bayes optimality, since a nonlinear Bayes estimator would also exploit the information carried by erasure itself.

\paragraph{Implications for sensing and learning.}
The separation of mechanisms in Theorem~\ref{thm:exponent} indicates which interventions can change the rate and which can only change the constant. In the information-limited regime with $\beta<\min(mT,1)$, raising the transmit power moves an estimator along a risk curve whose slope is $\beta$, and averaging frames shifts this curve without steepening it (Corollary~\ref{cor:shift}); the slope itself is determined by the lower tail of the persistent gain $G(\theta)$. The theory therefore suggests that interventions which reduce the prior mass of persistently weak information, such as additional viewpoints that observe the parts occluded or unfavourably oriented in one view, are the ones that can change the exponent; our experiments examine averaging over frames but not over viewpoints, so this remains a prediction. Proposition~\ref{prop:censor} yields a more direct design rule: thresholds applied before learning should be set relative to the noise level and not above the crossover $c\le1/v$, at which the measurement and the prior are equally informative, because a threshold relative to the strongest return introduces an error floor that does not decrease with the noise level and cannot be recovered after thresholding. On the learning side, Corollary~\ref{cor:joint} compares the two resources that reduce the regret: in the information-limited regime, halving the propagated regret costs either twice the unlabelled target data or $3.01/\beta_J$\,dB of signal-to-noise ratio, which is between 6.5 and 11.6\,dB if the median risk exponents measured on mmRadPose (0.26 to 0.46, Section~\ref{sec:exp-risk}) are taken as estimates of $\beta_J$, as Theorem~\ref{thm:exponents} permits in this regime. Theorem~\ref{thm:minimax} and Corollary~\ref{cor:repr} add that the correction requires an adaptation step that has access to information about the shift, and Proposition~\ref{prop:lan} together with the experiments of Section~\ref{sec:exp-adaptation} adds that, when the information depends on the pose, this step should model the mechanism rather than use the information as a precision weight. On recorded shifts, the part of the regret that a correction of the mean can remove is about 40\% for the orientation shift, and a correction of the first two moments between 63\% and 87\%, whereas neither helps for the action shift in our surrogate analysis. The experiments of Section~\ref{sec:exp-adaptation} also show that such a correction is effective when it acts on raw observations, and that its effect on the outputs of trained networks is limited both by the information that the outputs retain and by the change of their shrinkage between domains, so adaptation is better applied to the raw observations or to representations formed before the shrinkage towards the source prior.

\paragraph{Scope of the results.}
Three features of the analysis delimit what it establishes. First, the exact identity of Corollary~\ref{cor:gauss}, the minimax rate of Theorem~\ref{thm:minimax}, and the exponents of Theorem~\ref{thm:exponents} and Proposition~\ref{prop:erasedexp} are proved in the linear-Gaussian submodel, in which the conditional means are linear and the erasure pattern and the information, which may vary across observations, are independent of the pose; the decomposition of Theorem~\ref{thm:decomp} and the non-identifiability of Proposition~\ref{prop:selfmask} hold for arbitrary priors and pose-dependent mechanisms. For nonlinear sensing models, the equivalence between the Bayes risk and the capped functional rests on the criterion of \citet{wen2026fisher}, whose conditions we have not verified for the mmWave model. The semi-synthetic experiments show that the exponents persist for a multimodal prior with self-masking erasure, while the linear identity does not, so the Gaussian results should be read as describing the rates and the structure of the regret rather than its exact form. Second, the prior-shift analysis treats the measurement model as known on the whole target support, which for a learned estimator requires the source data to cover the configurations of the target population; the bounds that follow Theorem~\ref{thm:decomp} in addition use a bounded ratio between the two priors. When the source data contain no examples of the target configurations, the regret is dominated by coverage failures, which Section~\ref{sec:exp-exponents} separates from shrinkage bias empirically but which the theory does not describe. Third, several empirical quantities depend on choices of the analysis: the regret on recorded data is measured relative to a control rather than to the target Bayes estimator, an independent estimate of the information profile is available only for M4Human, where thresholding removes its lower tail, the erasure labels use the ground-truth joint positions, the decomposition of the regret in Section~\ref{sec:exp-scope} depends on the noise level of the surrogate measurement model, and the mmRadPose shift experiments rest on two test subjects, so their exponents carry bootstrap intervals of about $\pm0.04$.

\paragraph{Open problems.}
The most consequential open problem concerns coverage. Under the action shift of Section~\ref{sec:experiments}, about 70\% of the regret is not accounted for by a Bayes estimator exposed to the same shift, which indicates that the measurement map itself, and not only the prior, is learned from source data and fails outside their support. A theory of this effect would treat the map from radar observations to pose as an unknown function learned under covariate shift from partially observed targets, and would determine how the regret depends on the overlap between source and target configurations; Theorem~\ref{thm:minimax} corresponds to the limiting case in which this map is known. A second problem concerns information that depends on the pose. Proposition~\ref{prop:lan} establishes the product structure for such mechanisms only asymptotically and only for regular shift families, and it leaves open how the propagation factor scales with the noise level outside the Gaussian model, which the semi-synthetic experiments indicate follows the same exponents; a non-asymptotic version would also clarify whether the dependence of Theorem~\ref{thm:hetero} on the ratio $\lambda_\infty/\bar\lambda$ is needed for moderate $N$, since the asymptotic constant of Proposition~\ref{prop:lan} depends on $\bar\lambda$ alone. A third concerns the information profile: Theorem~\ref{thm:corr} assumes that the information of different parts is independent, whereas the persistent gain of several parts can be driven by a common factor such as the global orientation of the body, which changes the lower tail of the minimum information and possibly the regret exponent. A fourth concerns the information carried by erasure itself. Under self-masking, the event that a part is erased constrains its position, and a Bayes estimator uses this constraint through the erasure-aware conditional mean~\eqref{eq:condmean}; the trained networks of Section~\ref{sec:exp-propagation} instead follow the linear source conditional structure, and how much accuracy and robustness an estimator gains by exploiting the erasure event remains to be quantified. Relatedly, Theorem~\ref{thm:selfmask} assumes that erasure is driven by the innovation of the erased block, so that the erasure event carries no information about the visible pose; when erasure depends on both, the erasure event also informs the visible posterior, and the separation of the identifiable part from the price of self-masking remains to be established. Finally, the present analysis does not cover ambiguities that arise from the geometry of the sensor, such as poses that produce indistinguishable measurements because of the symmetry of an antenna array; \citet{wen2026fisher} identify such ambiguities as open for the capped bound, and a risk law on the corresponding quotient space would complement Theorem~\ref{thm:exponent}.

% ==================================================================
\section{Extended Related Work}\label{app:related}
% ==================================================================

\paragraph{Bayesian bounds under vanishing information.}
The van Trees inequality and its applications \citep{gill1995vantrees} give Bayesian Cram\'er--Rao bounds whose classical regime requires the prior average of the inverse information to be finite. \citet{wen2026fisher} treat the case in which information vanishes on a set of positive prior mass and relate the Bayes risk to the capped bound through its lower-tail exponent; they leave the verification of their conditions in other models with vanishing information as an open problem. We use their criterion as a tool, and our contribution on this side is the mechanism, pose-dependent visibility combined with scintillation and thresholding, together with the exponent separation of Theorem~\ref{thm:exponent}. The role of diversity in Corollary~\ref{cor:shift} parallels the distortion exponent of fading channels \citep{laneman2005source}, with the difference that here the weak information is determined by the parameter itself; for fluctuating radar targets, scintillation models go back to \citet{swerling1960probability}.

\paragraph{Learning with missing values.}
The Bayes predictor with missing covariates is in general nonlinear even when the data are linear, including under self-masking missingness \citep{lemorvan2020linear}, and minimax rates for linear models with missing values adapt to the distribution of missingness patterns \citep{ayme2022nearoptimal}. Identification under missingness not at random is characterized through graphical models by \citet{mohan2021graphical}, whose non-identifiability results underlie Proposition~\ref{prop:selfmask}. These works concern prediction from a fixed distribution; our results concern the regret of an estimator under a change of the target distribution, and the propagation of bias from observed to missing coordinates.

\paragraph{Distribution shift.}
Under label shift the marginal distribution of the target changes while the conditional distribution of the observation given the target is fixed, and unlabelled target data allow the shift to be estimated and corrected \citep{lipton2018detecting}. Prior shift under target-dependent erasure is the analogue of label shift for a continuous, partially observed target, with the additional feature that the distribution of erasure patterns changes with the prior. In the missingness-shift setting of \citet{zhou2023domain} and \citet{rockenschaub2024impact}, the data distribution is fixed and the missingness mechanism changes, which is the complementary case. Results~1--3 quantify, for our setting, both the value of unlabelled target data and its limit under self-masking.

\paragraph{Intermittent observations and mmWave sensing.}
Estimation from intermittently arriving measurements has been studied for dynamical systems, where the arrival probability determines whether the Kalman filter error remains bounded \citep{sinopoli2004kalman}; our erasures are instead determined by the state itself. Learning-based mmWave pose estimation has progressed through new datasets, sensor configurations, and network architectures, and the analyses of this paper are intended to complement these developments by identifying which properties of the data determine accuracy and robustness.

\end{document}